\documentclass[final,aps,reprint,amsfonts,amsmath,amssymb,eufrak,superscriptaddress]{revtex4-2}

\usepackage{epsfig}
\usepackage{color}
\usepackage[dvipsnames]{xcolor}
\usepackage{bm}
\usepackage{hyperref}
\hypersetup{
    draft=false, 
    bookmarksnumbered=true, 
    unicode=false, 
    pdfstartview={FitH}, 
    pdftitle={}, 
    pdfauthor={}, 
    pdfsubject={}, 
    pdfcreator={}, 
    pdfproducer={}, 
    pdfkeywords={}, 
    pdfnewwindow=true, 
    colorlinks=true, 
    linkcolor=NavyBlue, 
    citecolor=NavyBlue, 
    filecolor=NavyBlue, 
    urlcolor=NavyBlue 
}

\usepackage[lmargin=.7in,rmargin=.7in,tmargin=.7in,bmargin=1in]{geometry}

\usepackage{braket}

\usepackage{graphicx}
\usepackage{amsthm}

\newcommand{\todayd}{\the\year/\the\month/\the\day}

\newcommand{\bib}{\bibitem}

\newcommand{\Tr}{\mathrm{Tr}}

\newcommand{\bel}{\begin{easylist}}
\newcommand{\eel}{\end{easylist}}

\def\({\left(}
\def\){\right)}
\def\[{\left[}
\def\]{\right]}

\newcommand{\sumtwo}[2]%
{\mathop{\sum_{#1}}_{#2}}
\newcommand{\sumthree}[3]%
{\mathop{\mathop{\sum_{#1}}_{#2}}_{#3}}
\newcommand{\sumfour}[4]%
{\mathop{\mathop{\mathop{\sum_{#1}}_{#2}}_{#3}}_{#4}} 
\newcommand{\prodtwo}[2]%
{\mathop{\prod_{#1}}_{#2}}
\newcommand{\mintwo}[2]%
{\mathop{\min_{#1}}_{#2}}
\newcommand{\maxtwo}[2]%
{\mathop{\max_{#1}}_{#2}}
\newcommand{\maxthree}[3]%
{\mathop{\mathop{\max_{#1}}_{#2}}_{#3}}
\newcommand{\limtwo}[2]%
{\mathop{\lim_{#1}}_{#2}}
\newcommand{\suptwo}[2]%
{\mathop{\sup_{#1}}_{#2}}
\newcommand{\supthree}[3]%
{\mathop{\mathop{\sup_{#1}}_{#2}}_{#3}}
\newcommand{\supfour}[4]%
{\mathop{\mathop{\mathop{\sup_{#1}}_{#2}}_{#3}}_{#4}} 
\newcommand{\inftwo}[2]%
{\mathop{\inf_{#1}}_{#2}}
\newcommand{\infthree}[3]%
{\mathop{\mathop{\inf_{#1}}_{#2}}_{#3}}
\newcommand{\inffour}[4]%
{\mathop{\mathop{\mathop{\inf_{#1}}_{#2}}_{#3}}_{#4}} 

\newcommand{\ocite}[1]{[]}
\newtheorem{thm}{Theorem}
\newtheorem*{thm*}{Theorem}
\newtheorem{lm}[thm]{Lemma}

\theoremstyle{definition}

\theoremstyle{remark}
\newtheorem*{remark}{Remark}

\usepackage{mathtools}

\newcommand{\bal}{\begin{equation}\begin{aligned}}
\newcommand{\eal}{\end{aligned}\end{equation}}
\newcommand{\ketbra}[2]{|{#1}\rangle\!\langle{#2}|}

\usepackage{cleveref} 
\crefname{dfn}{definition}{definitions}
\Crefname{dfn}{Definition}{Definitions}
\crefname{thm}{theorem}{theorems}
\Crefname{thm}{Theorem}{Theorems}
\crefname{lm}{lemma}{lemmas}
\Crefname{lm}{Lemma}{Lemmas}
\crefname{pro}{proposition}{propositions}
\Crefname{pro}{Proposition}{Propositions}

\makeatletter
\renewcommand{\@cite}[1]{\textsuperscript{#1)}}
\makeatother

\providecommand{\mel}[3]{\langle #1\vert #2\vert #3\rangle}

\providecommand{\dtr}{d_{\mathrm{tr}}}

\theoremstyle{plain}
\newtheorem{theorem}{Theorem}
\renewcommand{\thetheorem}{S.\arabic{theorem}}

\newtheorem{proposition}[theorem]{Proposition}
\newtheorem{lemma}[theorem]{Lemma}
\newtheorem{corollary}[theorem]{Corollary}

\theoremstyle{definition}

\makeatletter
\newcommand{\TOmixedStartSupplementContents}{%
  \section*{Contents}%
  \@starttoc{stoc}%
  \let\TOmixed@mainaddcontentsline\addcontentsline
  \renewcommand{\addcontentsline}[3]{%
    \TOmixed@mainaddcontentsline{##1}{##2}{##3}%
    \def\TOmixed@tocfile{##1}%
    \def\TOmixed@tocname{toc}%
    \ifx\TOmixed@tocfile\TOmixed@tocname
      \TOmixed@mainaddcontentsline{stoc}{##2}{##3}%
    \fi
  }%
}
\let\auto@bib@innerbib\@empty
\makeatother
\begin{document}


\title{Asymptotic Decoupling of Thermodynamics and Quantum Theory\\ in Quantum Thermodynamics}

\author{
{Tatsuya Yamanouchi}
}
\email{yamanouchitatsuya@gmail.com}
\affiliation{
{Department of Basic Science, The University of Tokyo, 3-8-1 Komaba, Meguro, Tokyo, 153-8902, Japan} 
}%

\author{
{Fuga Ishii}
}
\email{fuga@i-shi-i.name}
\affiliation{
{College of Arts and Sciences, The University of Tokyo, 3-8-1 Komaba, Meguro, Tokyo 153-8902, Japan} 
}%

\author{
{Naoto Shiraishi}
}
\email{shiraishi@phys.c.u-tokyo.ac.jp}
\affiliation{
{Department of Basic Science, The University of Tokyo, 3-8-1 Komaba, Meguro, Tokyo, 153-8902, Japan}
}%
\affiliation{
{College of Arts and Sciences, The University of Tokyo, 3-8-1 Komaba, Meguro, Tokyo 153-8902, Japan} 
}

\begin{abstract}
The second law of thermodynamics provides a universal characterization of transformations between macroscopic equilibrium states. Understanding how this law is modified in microscopic quantum systems is a central problem in quantum thermodynamics. 
Microscopic state conversion is known to be subject to both thermodynamic and genuinely quantum constraints. However, it has remained unclear how these constraints jointly determine state convertibility under thermal operations.  Here, we establish a necessary and sufficient condition for asymptotic conversion between arbitrary quantum states under thermal operations in the independent and identically distributed setting. Specifically, we prove that the optimal conversion rate is the minimum of two rates: one determined by free energy and the other by quantum coherence. The role of quantum effects in asymptotic state conversion is thus entirely captured by the coherence constraint, with no additional restrictions arising from its interplay with the thermodynamic constraint. This strikingly simple characterization provides a unified understanding of how a familiar thermodynamic concept and an intrinsically quantum property together shape the thermodynamics of microscopic systems.
\end{abstract}

\maketitle

Thermodynamics and quantum theory are two well-established theoretical frameworks in physics. 
Thermodynamics deals with macroscopic systems and provides a complete characterization of state convertibility between equilibrium states~\cite{Callen-1985, Shimizu-2021, Lieb-1999}. 
In an isothermal environment, the ordering of free energies completely determines whether a state transformation is possible. 
At microscopic scales, on the other hand, it is quantum theory, rather than classical theory, that provides a faithful description of the physical world. 
Quantum theory features a variety of genuinely quantum phenomena, such as quantum coherence, which are absent from classical probabilistic descriptions.

How the laws governing thermodynamic state transformations are modified when thermodynamics is extended to microscopic systems is a profound question at the heart of quantum thermodynamics. 
A standard operational framework for addressing this question is provided by thermal operations, which describe processes realized by an energy-conserving interaction with a thermal bath~\cite{Janzing-2000, Horodecki-2013, Lostaglio-review, Sagawa-review}. 
Within this framework, necessary and sufficient conditions for state convertibility have been established in the classical setting, where microscopic states are described by classical probability distributions~\cite{Janzing-2000, Horodecki-2013, Scharlau-2018, Shiraishi-2020, Brandao-2013}. 
In particular, in the independent and identically distributed (i.i.d.) asymptotic regime, where many copies of one state are converted into many copies of another, the optimal conversion rate (the maximum asymptotic ratio of the number of output copies to that of input copies) is given by the ratio of the nonequilibrium free energies~\cite{Brandao-2013}. 
Thus, the familiar free-energy characterization of macroscopic thermodynamics is recovered in this setting.

This simple picture, however, no longer holds once the quantum nature of microscopic systems is taken into account. 
In the presence of energy coherence, state convertibility cannot be characterized by free energy alone~\cite{Lostaglio-2015-PRX, Cwiklinski-2015, Lostaglio-2015-NC}, and intrinsic quantum constraints severely restrict state convertibility even in the asymptotic regime~\cite{Marvian-2020}. 
The fundamental question is therefore how quantum theory modifies the classical laws of thermodynamics. 
Much of the previous work has circumvented the difficulty of treating quantum coherence directly, either by allowing access to an external source of coherence~\cite{Brandao-2013, Faist-2019, Sagawa-2021, Gour-2022} or by relaxing the conversion criterion~\cite{Shiraishi-Takagi-2025}, thereby recovering free-energy-based characterizations similar to those in the classical setting. 
These approaches, however, leave open the original question of how the quantum nature of microscopic systems modifies thermodynamic state conversion. 
A direct treatment of quantum coherence has recently been achieved for conversions between pure states with commensurate energy gaps~\cite{Yamanouchi-2026}.
In this setting, however, the entropy contribution to free energy vanishes identically, leaving an essential aspect of thermodynamics out of the problem.
Notably, results in the single-shot regime suggest that the interplay between thermodynamic and quantum constraints can give rise to additional restrictions that cannot be captured by either constraint alone~\cite{Cwiklinski-2015, Gour-2018, Ding-2021}. 
It has thus remained unclear what laws emerge when the thermodynamic and quantum aspects of microscopic systems come into play in their full generality.

Here, we fully resolve this problem by providing a complete characterization of asymptotic state convertibility under thermal operations for arbitrary states of finite-dimensional quantum systems. 
We prove that the optimal asymptotic conversion rate is simply the minimum of the following two rates: (i) the rate determined solely by free energy, as in the classical setting, and (ii) the rate obtained by imposing only the coherence constraints arising from energy conservation, without imposing the thermodynamic constraint. 
This characterization holds in the standard i.i.d. setting without resorting to any external nonequilibrium resources. 
Our result reveals a striking simplicity in the thermodynamics of microscopic quantum systems: quantum theory introduces no additional restrictions beyond those associated with energy coherence, and the thermodynamic and quantum constraints act independently, with the more restrictive of the two determining the optimal conversion rate. 
No further constraint arises from their interplay.

\bigskip
{\bf Thermal operations and asymptotic state conversion} ---
We consider state transformations in an isothermal environment at a fixed inverse temperature $\beta>0$. Thermal operations (TOs) constitute an operationally motivated class of thermodynamically allowed operations defined by their microscopic implementation through energy-conserving interactions with a thermal bath~\cite{Janzing-2000,Horodecki-2013}. Specifically, a quantum channel $\mathcal{E}$ is a thermal operation if and only if there exist an auxiliary system $E$ initially in its Gibbs state $\gamma_E$ at inverse temperature $\beta$ and an energy-conserving unitary $U$ such that
\begin{align}
    \mathcal{E}(\rho)
    =\Tr_{E'}\left[
        U(\rho\otimes\gamma_E)U^\dagger
    \right],
\end{align}
where $E'$ denotes the auxiliary system discarded after the interaction.

A natural setting for operationally characterizing nonequilibrium resources is state conversion in the i.i.d. asymptotic regime. In this setting, we transform $n$ copies of an initial state $\rho$ on a system $S$ with Hamiltonian $H_S$ into $m_n$ copies of a target state $\sigma$ on the same system. The Hamiltonian of $k$ copies is given by $H_S^{(k)}:=\sum_{i=1}^k H_{S_i}$, where $H_{S_i}$ acts as $H_S$ on the $i$th copy and as the identity on all other copies. An asymptotic conversion rate $R$ is said to be achievable if there exists a sequence of thermal operations $\{\mathcal{E}_n\}$ satisfying
\begin{align}
    \lim_{n\to\infty}
    d_{\mathrm{tr}}\left(
        \mathcal{E}_n(\rho^{\otimes n}),
        \sigma^{\otimes m_n}
    \right)=0,
    \qquad
    \lim_{n\to\infty}\frac{m_n}{n}=R,
\end{align}
where $d_{\mathrm{tr}}(\omega,\tau):=\|\omega-\tau\|_1/2$ is the trace distance. The optimal asymptotic conversion rate $R_{\mathrm{TO}}(\rho\to\sigma)$ is defined as the supremum of all achievable rates and quantifies the maximum asymptotic efficiency with which $\rho$ can be converted into $\sigma$ under thermal operations.

\bigskip
{\bf Thermodynamic and quantum constraints} --- 
In quantum thermodynamics with thermal operations, state conversion is known to be subject to at least two types of constraints, namely thermodynamic constraints on athermality and quantum constraints on coherence~\cite{Lostaglio-2015-PRX, Marvian-2022}. The individual roles of these constraints in asymptotic state conversion have been extensively studied. The thermodynamic constraint can be captured by considering Gibbs-preserving operations (GPOs), which preserve the Gibbs state. The optimal asymptotic conversion rate under GPOs is determined by the ratio of the nonequilibrium free energies, expressed in terms of the quantum relative entropy $D(\,\cdot\,\|\,\cdot\,)$ with respect to the Gibbs state $\gamma_S$~\cite{Matsumoto-2010,Buscemi-2019}:
\begin{align}\label{eq:GPO}
    R_{\mathrm{GPO}}(\rho\to\sigma)
    =\frac{D(\rho\|\gamma_S)}{D(\sigma\|\gamma_S)}.
\end{align}
For conversions between energy-diagonal states, GPOs and TOs have the same state-conversion power~\cite{Janzing-2000, Horodecki-2013, Scharlau-2018, Shiraishi-2020}. Once energy coherence is present, however, Gibbs preservation alone no longer determines state convertibility under TOs. Indeed, in the single-shot setting, GPOs can transform an energy eigenstate of maximal energy into an arbitrary state of the same system, whereas TOs cannot generate coherence between distinct energy levels from this input state~\cite{Faist-2015}. Moreover, implementing certain GPOs requires an infinite amount of coherence~\cite{Tajima-2025}. One source of this gap lies in the additional restrictions that the law of energy conservation imposes on the manipulation of energy coherence under TOs.

This intrinsically quantum constraint has been studied within the resource theory of asymmetry, particularly under time-translation covariant operations (COs), which cannot break any time-translation symmetry of the input state~\cite{Marvian-2013,Marvian-2014,Marvian-2020,Marvian-2022,Yamaguchi-2026-pure,Yamaguchi-2026-mixed}. 
Recent progress has established that the optimal asymptotic conversion rate under COs, $R_{\mathrm{CO}}(\rho\to\sigma)$, is characterized by a family of metric-adjusted quantum geometric tensors (QGTs), together with the requirement that every time-translation symmetry of the input state is also a symmetry of the target state~\cite{Yamaguchi-2026-mixed}. The physical meaning of this characterization becomes particularly transparent for pure states with commensurate energy gaps. In this case, the QGTs reduce to a single scalar quantity, the energy variance, and the optimal conversion rate is given by the energy-variance ratio whenever the symmetry condition is satisfied.

\begin{figure}[t]
    \centering
    \includegraphics[width=0.7\columnwidth]{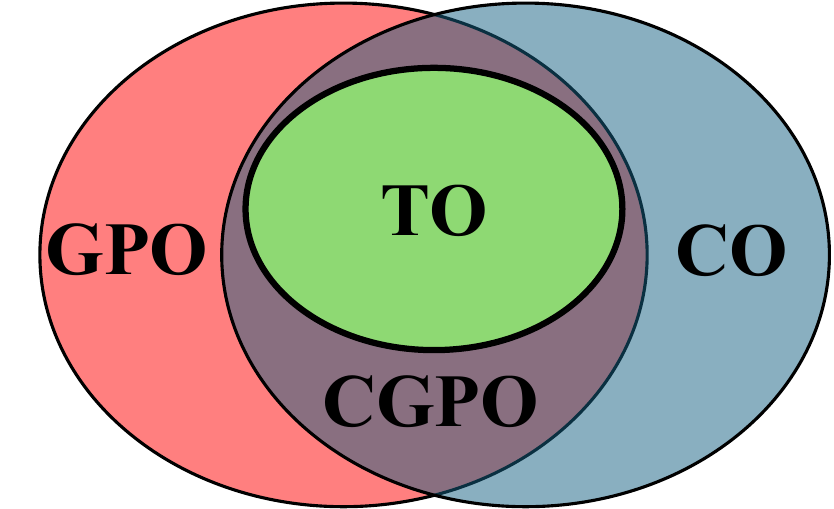}
    \caption{
        \textbf{Relations among thermodynamic operation classes.}
        Gibbs-preserving operations (GPOs) preserve the Gibbs state, and time-translation covariant operations (COs) commute with time translations. Covariant Gibbs-preserving operations (CGPOs) are defined as the intersection of these two classes. Thermal operations (TOs) form a strict subset of CGPOs, as they must be implemented through energy-conserving unitary interactions with a thermal bath.
    }
    \label{fig:operation-classes}
\end{figure}

Although the constraints arising from athermality and coherence have each been characterized, a full understanding of state convertibility under TOs has remained elusive. The difficulty is twofold. First, imposing Gibbs preservation and time-translation covariance simultaneously may introduce additional restrictions beyond those imposed by each condition separately. Indeed, in the single-shot regime, a transformation achievable under GPOs and COs separately is not necessarily achievable under operations satisfying both properties, known as covariant Gibbs-preserving operations (CGPOs)~\cite{Cwiklinski-2015, Gour-2018} (Fig.~\ref{fig:operation-classes}). 
Second, even a complete characterization of state convertibility under CGPOs would provide only necessary conditions for convertibility under TOs, since CGPOs can realize certain state transformations that are impossible under TOs~\cite{Ding-2021}. Moreover, certain CGPOs require an additional work resource to implement~\cite{Alexander-2026}. Consequently, the constraints obtained from GPOs and COs separately provide only an upper bound on the optimal conversion rate under TOs. Whether this bound can be attained is far from obvious.

\bigskip

{\bf Previous approaches to coherent state conversion} ---
Owing to the difficulties described above, much of the previous work has focused on modified problem settings that circumvent the need to explicitly deal with quantum coherence.

One such approach is to allow additional resources, such as external sources of coherence, to assist the conversion. In such assisted settings, the conditions for asymptotic state conversion reduce to those of the classical case, with no additional restrictions arising from the quantum aspect of the problem~\cite{Brandao-2013, Sagawa-2021, Faist-2019, Gour-2022}. Another approach is to adopt a weaker notion of conversion known as marginal asymptotic conversion, in which each output subsystem is required to approach the target state locally, while the global output need not approach an i.i.d. product of the target state. This relaxation considerably weakens the restrictions imposed by quantum coherence~\cite{Shiraishi-Takagi-2024, Kondra-2024}, and the classical picture of state conversion based on free energy is recovered~\cite{Shiraishi-2025, Shiraishi-Takagi-2025}. Although these approaches have shown that modifying the problem setting can eliminate the constraints arising from quantum coherence, they leave open the question of how the quantum nature of states quantitatively constrains state conversion under TOs alone in the standard i.i.d. setting.

More recently, the optimal conversion rate under TOs has been characterized for conversions between pure states in the fully quantum regime~\cite{Yamanouchi-2026}. Although this result explicitly accounts for quantum coherence under TOs, the restriction to pure states renders the entropic contribution to free energy trivial, leaving an important aspect of thermodynamics unaddressed.

Taken together, previous studies of asymptotic state conversion under TOs have not fully accounted for both the thermodynamic and quantum aspects of the problem. As discussed in Refs.~\cite{Gour-2022,Lipka-Bartosik-2024,Yamaguchi-2026-pure}, characterizing asymptotic state conversion under TOs in the fully quantum regime remains an important open problem in identifying the thermodynamic resources in microscopic quantum systems.

\bigskip
{\bf Optimal asymptotic conversion rate under thermal operations} --- 
We now present our main result, which provides the optimal asymptotic conversion rate under thermal operations for arbitrary states, including states with energy coherence. The detailed proof is provided in the Supplemental Material~\cite{SM}.

\begin{thm}\label{thm:main-letter}
For arbitrary states $\rho$ and $\sigma$ on a finite-dimensional quantum system, the optimal asymptotic conversion rate under thermal operations is given by
\begin{align}
    R_\mathrm{TO}(\rho\to\sigma)
    =
    \min\left\{
    R_\mathrm{GPO}(\rho\to\sigma), R_\mathrm{CO}(\rho\to\sigma)
    \right\},
\end{align}
where $R_\mathrm{GPO}(\rho\to\sigma)$ is the optimal conversion rate under Gibbs-preserving operations given in Eq.~\eqref{eq:GPO}, and $R_\mathrm{CO}(\rho\to\sigma)$ is the optimal conversion rate under time-translation covariant operations characterized in Ref.~\cite{Yamaguchi-2026-mixed}.
\end{thm}

This resolves a major open problem in quantum thermodynamics.
In particular, our result establishes that asymptotic state conversion under TOs between general quantum states is fully governed by the constraints arising from athermality and quantum coherence. We stress that this characterization holds without external nonequilibrium resources or any relaxation of the standard i.i.d. conversion criterion. 

State conversion under TOs could, in principle, be subject to quantum restrictions beyond those captured by time-translation covariance, as is indeed the case in the single-shot regime. Our theorem shows that no such additional restriction survives in the i.i.d. asymptotic regime: once the free-energy constraint is accounted for, the remaining quantum limitations are exactly those governing coherence manipulation under COs. In this sense, quantum coherence fully accounts for the restrictions that distinguish thermodynamic state conversion in the quantum regime from the classical free-energy picture.

Moreover, the two limits arising from athermality and coherence combine through a simple minimum to determine the optimal conversion rate. Thus, imposing Gibbs preservation and time-translation covariance simultaneously introduces no further restriction on asymptotic state conversion. This establishes an operational picture of microscopic thermodynamics in which two independent resources, athermality and quantum coherence, completely determine state convertibility.


Our result also reveals a surprising relation between two classes of thermodynamic operations. Since every TO is a CGPO, our theorem immediately implies the coincidence of the optimal conversion rates under TOs and CGPOs:
\begin{align}
    R_{\mathrm{TO}}(\rho\to\sigma)
    =
    R_{\mathrm{CGPO}}(\rho\to\sigma).
\end{align}
Thus, although CGPOs outperform TOs in the single-shot regime, they have the same asymptotic conversion power. This equivalence provides a top-down characterization of the asymptotic conversion power of TOs, which are defined in a bottom-up manner through energy-conserving interactions with a thermal bath.



\bigskip
{\bf Proof sketch} --- 
We now outline the proof of Theorem~\ref{thm:main-letter}. Since the converse bound follows directly from the fact that every TO is both a GPO and a CO, the main task is to establish achievability by constructing a sequence of thermal operations that attains any rate $R$ below both $R_{\mathrm{GPO}}(\rho\to\sigma)$ and $R_{\mathrm{CO}}(\rho\to\sigma)$. 
We first show, in the vanishing-error setting, that approximate catalysts prepared in pure energy eigenstates can always be removed under thermal operations. 

\begin{lm}\label{thm:letter-catalyst-elimination}
    Let $\rho$ and $\sigma$ be states on finite-dimensional systems $X$ and $Y$, respectively, and let $\ket{c}$ be a pure energy eigenstate of a finite-dimensional approximate catalyst $C$. Suppose that there exists a thermal operation $\mathcal{E}: XC\to YC$  satisfying
    \begin{align}
    \dtr\left(
    \mathcal{E}
    \left(
    \rho\otimes\ketbra{c}{c}
    \right),
    \sigma\otimes\ketbra{c}{c}
    \right)
    \le \varepsilon .
    \end{align}
    Then there exists a thermal operation $\widetilde{\mathcal{E}}:X\to Y$ such that
    \begin{align}
        \dtr\left(
        \widetilde{\mathcal{E}}(\rho),\sigma
        \right)
        \le
        \varepsilon + \sqrt{\varepsilon}.
    \end{align}
\end{lm}

Under thermal operations, pure catalysts are known to be useless when they are recovered exactly~\cite{Wilming-2017, vanLuijk-2023}. Lemma~\ref{thm:letter-catalyst-elimination} extends these results to approximate catalysts in pure energy eigenstates, providing an error bound that is independent of the catalyst dimension. To explain the key idea, we consider the case $X=Y$. Let $E$ be an auxiliary system  and $U_{XEC}$ be an energy-conserving unitary implementing the catalytic thermal operation $\mathcal{E}$. We define an operator $K_{XE}:=\mel{c}{U_{XEC}}{c}$, which conserves total energy but need not be unitary. The catalytic conversion implies that $K_{XE}$ already approximately realizes the desired conversion from $\rho$ to $\sigma$ with error bounded by $\varepsilon$. Using the polar decomposition of $K_{XE}$, we can show that $K_{XE}$ can be replaced by an energy-conserving unitary $V_{XE}$ with an additional error of at most $\sqrt{\varepsilon}$. A thermal operation defined by the auxiliary system $E$ and the energy-conserving unitary $V_{XE}$ gives the desired non-catalytic conversion $\widetilde{\mathcal{E}}$.

\begin{figure}[t]
    \centering
    \includegraphics[width=\columnwidth]
        {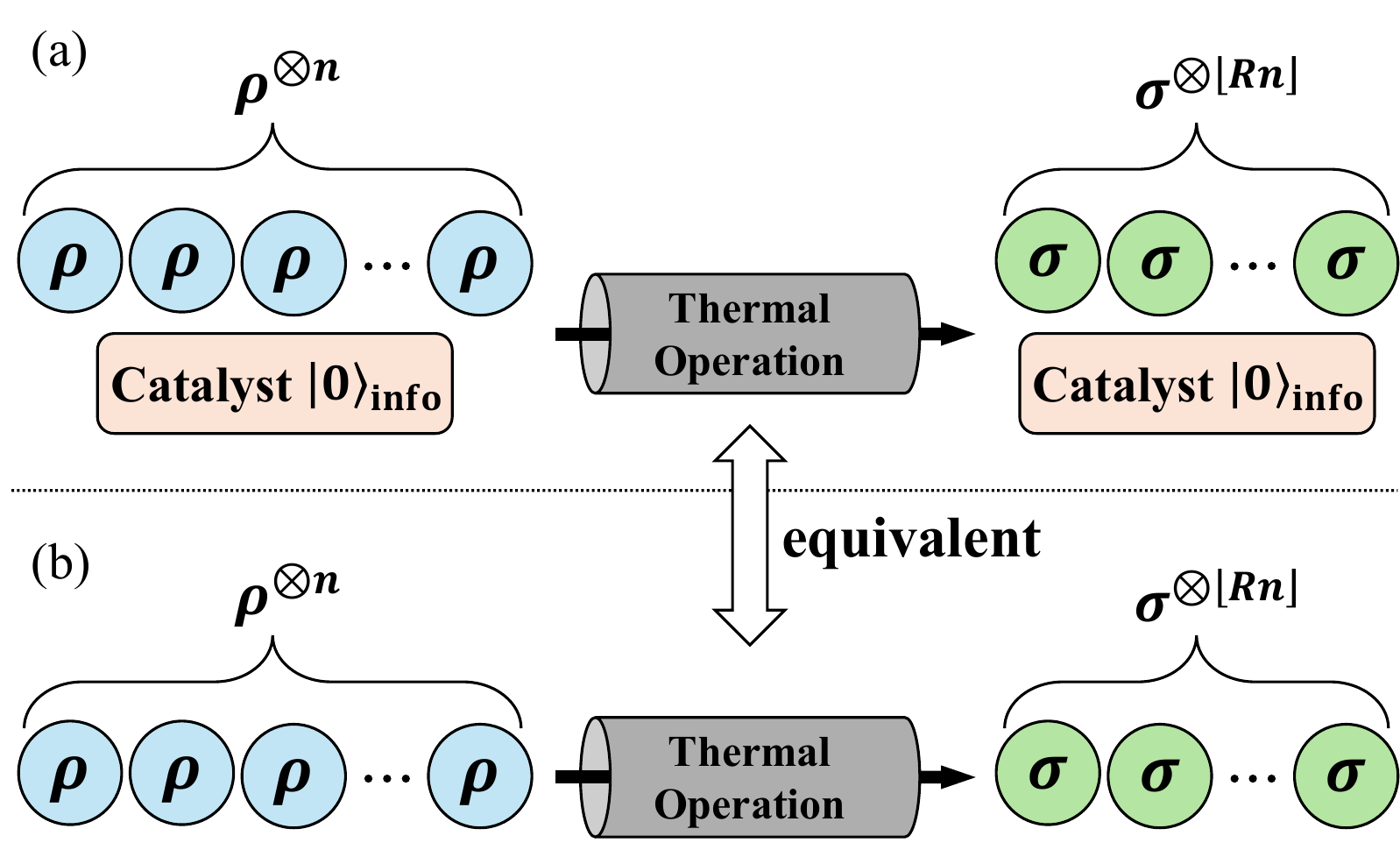}
    \caption{
    \textbf{Basic strategy of the achievability proof.}
    (a) We first construct a catalytic thermal operation that approximately converts $\rho^{\otimes n}$ into $\sigma^{\otimes \lfloor Rn\rfloor}$ using a catalyst in a pure energy eigenstate $\ketbra{0}{0}_\mathrm{info}$.
    (b) By Lemma~\ref{thm:letter-catalyst-elimination}, the existence of the catalytic conversion implies the existence of a corresponding thermal operation without a catalyst.
    }
    \label{fig:protocol}
\end{figure}

In view of Lemma~\ref{thm:letter-catalyst-elimination}, it suffices to construct a sequence of thermal operations that converts $\rho^{\otimes n}$ to $ \sigma^{\otimes \lfloor Rn\rfloor}$ with the aid of a catalyst in a pure energy eigenstate. We take the catalyst to be a $D_n$-dimensional system with a trivial Hamiltonian $H_{\mathrm{info}}=0$ called an information battery~\cite{Faist-2015-info, Faist-2021}. Its Gibbs state is maximally mixed: $\gamma_\mathrm{info} = I_\mathrm{info}/D_n$, and its nonequilibrium free energy is stored entirely as its purity. Using a pure energy eigenstate $\ket{0}_\mathrm{info}$, we construct a catalytic protocol that approximately realizes the conversion $\rho^{\otimes n}\otimes \ketbra{0}{0}_\mathrm{info}\to\sigma^{\otimes \lfloor Rn\rfloor}\otimes \ketbra{0}{0}_\mathrm{info}$~(Fig.~\ref{fig:protocol}).

Our construction of the catalytic thermal operation begins with a covariant state conversion. Since $R<R_{\mathrm{CO}}(\rho\to\sigma)$, there exists a sequence of covariant operations $\{\Lambda_n\}$ such that $\Lambda_n(\rho^{\otimes n})\simeq\sigma^{\otimes \lfloor Rn\rfloor}$. 
Taking an energy-conserving Stinespring dilation of $\Lambda_n$~\cite{Marvian-2020}, we obtain an auxiliary system $E_n$ in an energy eigenstate $\ket{0}_{E_n}$ and an energy-conserving unitary $U_n$ such that
\begin{align}
    \Lambda_n(\rho^{\otimes n})
    =
    \Tr_{E_n'}\left[
        U_n
        \left(
            \rho^{\otimes n}
            \otimes
            \ketbra{0}{0}_{E_n}
        \right)
        U_n^\dagger
    \right].
\end{align}
The catalytic conversion is implemented in three steps:
\begin{enumerate}
    \item \textbf{Preparation of an auxiliary system.}
    We use the catalyst $\ketbra{0}{0}_\mathrm{info}$ to prepare the initial ancilla state $\ketbra{0}{0}_{E_n}$. Since both the input and output states are energy-diagonal, we can verify that this conversion is possible using the thermo-majorization criterion~\cite{Horodecki-2013, Shiraishi-2020}.

    \item \textbf{Energy-conserving unitary evolution.}
    We apply the energy-conserving unitary $U_n$ to $\rho^{\otimes n}\otimes \ketbra{0}{0}_{E_n}$ to obtain $\Omega_n:=U_n(\rho^{\otimes n}\otimes \ketbra{0}{0}_{E_n})U_n^\dagger$.

    \item \textbf{Recovery of the catalyst.}
    We restore the catalyst to its original pure state while preserving the reduced state $\omega_n:=\Tr_{E_n'}\Omega_n$ on the output system.
\end{enumerate}

The main technical challenge in this protocol lies in the third step. By construction, the marginal state of the output system after the second step is already close to the target state: $\omega_n:= \Tr_{E_n'}\Omega_n\simeq \sigma^{\otimes \lfloor Rn \rfloor}$, but the information battery was discharged in the first step and must now be restored to its original pure state. A crucial observation is that $\Omega_n$ generally contains nonequilibrium free energy in the output ancilla $E_n'$ as well as correlations between the output system and $E_n'$. If these nonequilibrium resources can be harnessed, it may be possible to restore the information battery to its original pure state. We show that this is indeed possible using the conditional erasure protocol developed in Ref.~\cite{Faist-2021}. The free-energy bound $R<R_{\mathrm{GPO}}(\rho\to\sigma)$ ensures that enough nonequilibrium free energy can be recovered through conditional erasure to fully recharge the information battery.

Since thermal operations are closed under composition and the error in each step vanishes as $n\to\infty$, the overall protocol realizes the desired catalytic transformation with vanishing error. Lemma~\ref{thm:letter-catalyst-elimination} then allows us to remove the information-battery catalyst, showing that the conversion from $\rho^{\otimes n}$ to $\sigma^{\otimes \lfloor Rn\rfloor}$ is achievable by non-catalytic thermal operations.

\bigskip
{\bf Implications and outlook} --- 
In this work, we have derived a necessary and sufficient condition for asymptotic state conversion under thermal operations in the fully quantum setting. Our result establishes an operational picture of quantum thermodynamics in which two independent resources, athermality and quantum coherence, jointly and completely determine state convertibility in microscopic systems.

Two aspects of our result are worth highlighting. First, our protocol treats a covariant operation as a black box, requiring only the existence of a suitable covariant operation rather than its explicit construction. This suggests that our protocol may also be applicable to state conversions under symmetries other than time translation symmetry. Second, Lemma~\ref{thm:letter-catalyst-elimination} establishes a general catalyst-removal result for approximate catalysts prepared in pure energy eigenstates, without assuming an i.i.d. structure. We expect that this lemma will be broadly useful for studying state conversion under TOs in the vanishing-error setting.

Several important questions remain for future research. For conversions to energy-diagonal target states, second-order asymptotics have been studied~\cite{Lipka-Bartosik-2024}. Extending this analysis to general coherent states is an important direction, as the competition between the thermodynamic and quantum aspects may give rise to new structures in finite-size corrections. Another fundamental question is how far the simple decoupling of the constraints on athermality and coherence  extends beyond the i.i.d. setting, particularly to correlated quantum many-body systems. Resolving this question could deepen our understanding of the role of quantum coherence in macroscopic quantum systems.

\bigskip

{\bf \normalsize Note added}

During the preparation of this manuscript, we became aware of an independent result by Yosuke Mitsuhashi and Hiroyasu Tajima, which appeared on arXiv concurrently with the present work. Both works independently establish the same optimal asymptotic conversion rate under thermal operations in the absence of additional symmetry constraints.

\bigskip

{\bf \normalsize Data availability}

No datasets were generated or analyzed during this study.

\bigskip

{\bf \normalsize Acknowledgments}

This work was supported by Grant-in-Aid
for Early-Career Scientists 26K17048, Grant-in-Aid for
Transformative Research Areas (B) 26K00021, JST
ERATO Grant Number JPMJER2302, and World-Leading Innovative Graduate Study Program for Advanced Basic Science Course at the University of Tokyo.

\bigskip

{\bf \normalsize Author contributions}

All authors contributed to all aspects of this work.

\bigskip

{\bf \normalsize Competing interests}

The authors declare no competing interests.

\bigskip

{\bf \normalsize AI statement}

ChatGPT (OpenAI) was used to assist in developing the state-conversion protocol and preparing the manuscript. The authors independently verified all mathematical results and take full responsibility for the content of this work.

\newpage

\onecolumngrid

\newcommand{\vo}{\upsilon}
\newcommand{\midskip}{\vspace{3pt}}

\setcounter{equation}{0}

\makeatletter
\def\shorttableofcontents#1#2{\bgroup\c@tocdepth=#2\@restonecolfalse
  \settowidth\js@tocl@width{\headfont\prechaptername\postchaptername}%
  \settowidth\@tempdima{\headfont\appendixname}%
  \ifdim\js@tocl@width<\@tempdima \setlength\js@tocl@width{\@tempdima}\fi
  \ifdim\js@tocl@width<5zw \divide\js@tocl@width by 5 \advance\js@tocl@width 4zw\fi
\if@tightshtoc
    \parsep\z@
  \fi
  \if@twocolumn\@restonecoltrue\onecolumn\fi
  \@ifundefined{chapter}%
  {\section*{{#1}
        \@mkboth{\uppercase{#1}}{\uppercase{#1}}}}%
  {\chapter*{{#1}
        \@mkboth{\uppercase{#1}}{\uppercase{#1}}}}%
  \@startshorttoc{toc}\if@restonecol\twocolumn\fi\egroup}
\makeatother


\newpage

\setcounter{page}{1}

\begin{center}
{\large \bf Supplemental Material for\\
``Asymptotic Decoupling of Thermodynamics and Quantum Theory\\ in Quantum Thermodynamics''}
 \\
 \vspace*{0.3cm}
 Tatsuya Yamanouchi, Fuga Ishii, and Naoto Shiraishi  \\
 \vspace*{0.3cm}

\end{center}

\setcounter{section}{0}
\setcounter{subsection}{0}
\setcounter{subsubsection}{0}
\setcounter{equation}{0}
\setcounter{theorem}{0}
\setcounter{figure}{0}
\setcounter{table}{0}
\renewcommand{\theequation}{S.\arabic{equation}}
\renewcommand{\thetheorem}{S.\arabic{theorem}}
\renewcommand{\thefigure}{S.\arabic{figure}}
\renewcommand{\thetable}{S.\arabic{table}}

\providecommand{\theHsection}{}
\providecommand{\theHsubsection}{}
\providecommand{\theHsubsubsection}{}
\providecommand{\theHequation}{}
\providecommand{\theHtheorem}{}
\providecommand{\theHfigure}{}
\providecommand{\theHtable}{}
\renewcommand{\theHsection}{supp.\arabic{section}}
\renewcommand{\theHsubsection}{supp.\arabic{section}.\arabic{subsection}}
\renewcommand{\theHsubsubsection}{supp.\arabic{section}.\arabic{subsection}.\arabic{subsubsection}}
\renewcommand{\theHequation}{supp.\arabic{equation}}
\renewcommand{\theHtheorem}{supp.\arabic{theorem}}
\renewcommand{\theHfigure}{supp.\arabic{figure}}
\renewcommand{\theHtable}{supp.\arabic{table}}

\hypersetup{
  colorlinks=true,
  linkcolor=NavyBlue,
  citecolor=NavyBlue,
  urlcolor=NavyBlue
}
\allowdisplaybreaks[1]
\pagestyle{plain}
In this Supplemental Material, we provide proofs of the results presented in the main text. In Section~\ref{sec:preliminaries}, we introduce the basic concepts needed to formulate our results. In Section~\ref{sec:main-result}, we state our main theorem. In Section~\ref{sec:catalyst-elimination}, we establish a general catalyst-removal theorem. Finally, in Section~\ref{sec:catalytic-conversion}, we construct a catalytic conversion protocol and combine it with the catalyst-removal theorem to complete the achievability proof of the main theorem.

\TOmixedStartSupplementContents

\section{Preliminaries}\label{sec:preliminaries}

In this section, we introduce the notation and state the existing results needed to formulate our main theorem.

Throughout this work, all Hilbert spaces are finite-dimensional and all logarithms are natural. We use units in which $\hbar=1$. For a quantum system $X$, we denote its Hilbert space and Hamiltonian by $\mathcal H_X$ and $H_X$, respectively. The set of density operators acting on $\mathcal{H}_X$ is denoted by $\mathcal D(\mathcal H_X)$. 

We consider state conversions in an isothermal environment at a fixed inverse temperature $\beta>0$. The Gibbs state of system $X$ is defined as 
\begin{align}
    \gamma_X:=\frac{e^{-\beta H_X}}{\Tr[e^{-\beta H_X}]}.
\end{align}
Thermal operations provide an operationally motivated framework for studying state convertibility under thermodynamic constraints in microscopic quantum systems~\cite{SM:Janzing-2000, SM:Horodecki-2013}. Under thermal operations, one may introduce an arbitrary auxiliary system in its Gibbs state, apply any energy-conserving unitary on the composite system, and discard any subsystem. More precisely, a completely positive and trace-preserving (CPTP) map $\mathcal E:\mathcal B(\mathcal H_A)\to\mathcal B(\mathcal H_B)$ is a thermal operation if and only if there exist an auxiliary system $E$ and an energy-conserving unitary $U$ on $\mathcal{H}_A\otimes \mathcal{H}_E$ such that 
\begin{align}
    \mathcal E(\,\cdot\,)=\Tr_{E'}[U(\,\cdot\,\otimes\gamma_E)U^\dagger].
\end{align}
Here, $E$ denotes the auxiliary system initially prepared in the Gibbs state $\gamma_E$, whereas $E'$ denotes the subsystem discarded after the application of $U$. The unitary $U$ conserves the total energy:
\begin{align}
    [U,H_{\mathrm{tot}}]=0,\qquad H_{\mathrm{tot}}:=H_A\otimes I_E+I_A\otimes H_E.
\end{align}
The input composite system $AE$ and the output composite system $BE'$ are two decompositions of the same total system, satisfying
\begin{align}
    \mathcal H_A\otimes\mathcal H_E
=\mathcal H_B\otimes\mathcal H_{E'},\qquad
H_{\mathrm{tot}}=H_B\otimes I_{E'}+I_B\otimes H_{E'}.
\end{align}
In the following, we sometimes omit the identity operators and write, for example, $H_{\mathrm{tot}}=H_B+ H_{E'}$.

Thermal operations satisfy two key properties~\cite{SM:Lostaglio-2015}. The first is the Gibbs-preserving condition, which ensures that the Gibbs state is mapped to the Gibbs state: $\mathcal E(\gamma_A)=\gamma_B$. Any CPTP map satisfying this condition is called a Gibbs-preserving operation. The second is time-translation covariance:
\begin{align}\label{eq:covariance}
    \mathcal E(e^{-iH_At}(\,\cdot\,)e^{iH_At})=e^{-iH_Bt}\mathcal E(\,\cdot\,)e^{iH_Bt}
\end{align}
for all $t\in\mathbb R$, which ensures that every time-translation symmetry of the initial state is also a symmetry of the output state. This property originates from the law of energy conservation and imposes genuinely quantum restrictions on the manipulation of energy coherence. Any CPTP map satisfying time-translation covariance is called a time-translation covariant operation, which we refer to simply as a covariant operation. 

Let $S$ be a $d$-dimensional quantum system with Hamiltonian $H_S$. We write $S^{\otimes n}$ for $n$ copies of the original system $S$ and define its Hamiltonian by
\begin{align}
    H_S^{(n)}:=\sum_{\ell=1}^n I_S^{\otimes(\ell-1)}\otimes H_S\otimes I_S^{\otimes(n-\ell)}.
\end{align}
We study asymptotic state conversion between quantum states $\rho, \sigma\in \mathcal{D}(\mathcal{H}_S)$ under thermal operations in the independent and identically distributed (i.i.d.) regime. In this setting, a conversion rate $R\ge0$ is said to be achievable if there exist sequences of thermal operations $\{\mathcal E_n:\mathcal{B}(\mathcal{H}_S^{\otimes n})\to \mathcal{B}(\mathcal{H}_S^{\otimes m_n})\}_{n=1}^\infty$ and nonnegative integers $\{m_n\}_{n=1}^\infty$ such that
\begin{align}
    \lim_{n\to\infty}\dtr\bigl(\mathcal E_n(\rho^{\otimes n}),\sigma^{\otimes m_n}\bigr)=0,\qquad
    \lim_{n\to\infty}\frac{m_n}{n}=R,
\end{align}
where $\dtr(\,\cdot\,,\,\cdot\,)$ is the trace distance defined by
\begin{align}
    \dtr(\omega,\tau):=\frac12\|\omega-\tau\|_1,\qquad
    \|A\|_1:=\Tr\sqrt{A^\dagger A}.
\end{align}
The central quantity that governs asymptotic state convertibility is the optimal asymptotic conversion rate $R_\mathrm{TO}(\rho\to\sigma)$, which is defined as the supremum over all achievable conversion rates under thermal operations:
\begin{align}
    R_{\mathrm{TO}}(\rho\to\sigma)
    :=\sup\{R\ge0:R\text{ is achievable under thermal operations}\}.
\end{align}
Similarly, we denote the optimal asymptotic conversion rates under Gibbs-preserving operations and covariant operations by $R_{\mathrm{GPO}}(\rho\to\sigma)$ and $R_{\mathrm{CO}}(\rho\to\sigma)$, respectively. Since thermal operations are Gibbs-preserving and time-translation covariant, $R_{\mathrm{GPO}}(\rho\to\sigma)$ and $R_{\mathrm{CO}}(\rho\to\sigma)$ provide natural upper bounds on $R_{\mathrm{TO}}(\rho\to\sigma)$. In the remainder of this section, we review existing results on asymptotic conversion under these two classes of operations.

We first recall the result on Gibbs-preserving operations. For a state $\omega \in \mathcal{D}(\mathcal{H}_X)$, we define the relative entropy with respect to the Gibbs state by
\begin{align}
    D(\omega\|\gamma_X):=\Tr[\omega\log\omega]-\Tr[\omega\log\gamma_X].
\end{align}
This quantity can alternatively be expressed as 
\begin{equation}
\begin{aligned}
D(\omega\|\gamma_X)=\beta (F(\omega)-F(\gamma_X)),
\end{aligned}
\end{equation}
where $F(\omega)$ is the nonequilibrium free energy defined by
\begin{align}
    F(\omega):= \Tr [H_X \omega] - \beta^{-1} S(\omega), \qquad S(\omega):= -\Tr [\omega\log \omega].
\end{align}
Therefore, $D(\omega\|\gamma_X)$ quantifies the excess nonequilibrium free energy above its equilibrium value. The optimal conversion rate under Gibbs-preserving operations is given by the free-energy ratio of the input and output states.

\begin{proposition}[Matsumoto~\cite{SM:Matsumoto-2010}, Buscemi, Sutter, and Tomamichel~\cite{SM:Buscemi-2019}]
For any states $\rho,\sigma\in\mathcal D(\mathcal H_S)$, the optimal asymptotic conversion rate under Gibbs-preserving operations is given by
\begin{align}
    R_{\mathrm{GPO}}(\rho\to\sigma)=\frac{D(\rho\|\gamma_S)}{D(\sigma\|\gamma_S)}.
\end{align}
\end{proposition}
\begin{remark}
    If $\sigma=\gamma_S$, the free-energy ratio is understood to be $\infty$, including when $\rho=\gamma_S$.
\end{remark}

We next recall the result on covariant operations. Let
\begin{align}
    \mathbb T :=\overline{\{e^{-iH_S t}:t\in\mathbb R\}}
\end{align}
be the compact closure of the time-translation group generated by $H_S$. For a state $\omega\in\mathcal D(\mathcal H_S)$, we define its symmetry subgroup by
\begin{align}
    \mathrm{Sym}_{\mathbb T}(\omega)
    :=\{U\in\mathbb T:U\omega U^\dagger=\omega\}.
\end{align}
This subgroup consists of all time translations under which $\omega$ is invariant. To quantify the asymmetry of quantum states, we introduce a family of metric-adjusted quantum geometric tensors (QGTs)~\cite{SM:Yamaguchi-2026}. Let $\{X_a\}_{a=1}^{\dim\mathbb T}$ be the Hermitian generators corresponding to a basis of the Lie algebra of $\mathbb T$. For a spectral decomposition $\omega=\sum_j\lambda_j|j\rangle\langle j|$, the $f_q$-quantum Fisher information matrix $\mathcal F_\omega^{f_q}$, associated with $f_q(x)=(1-q)+qx$, is defined by
\begin{align}
    (\mathcal F_\omega^{f_q})_{ab}
    :=
    \sum_{\substack{j,k\\
    (1-q)\lambda_k+q\lambda_j>0}}
    \frac{
    (\lambda_j-\lambda_k)^2
    \mel{k}{X_a}{j} 
    \mel{j}{X_b}{k}
    }{
    (1-q)\lambda_k+q\lambda_j
    },
\end{align}
for $q\in(0,1)$. The metric-adjusted QGT is then defined as
\begin{align}
    \mathcal Q_\omega^q
    :=q(1-q)\mathcal F_\omega^{f_q}.
\end{align}
We extend this definition to $q=0,1$ by continuity, setting $\mathcal Q_\omega^0:=\lim_{q\to0^+}\mathcal Q_\omega^q$ and $\mathcal Q_\omega^1:=\lim_{q\to1^-}\mathcal Q_\omega^q$.

Applying Theorem~1 of Ref.~\cite{SM:Yamaguchi-2026} to the compact time-translation group $\mathbb T$ yields the following characterization of the optimal asymptotic conversion rate under covariant operations in terms of the metric-adjusted QGT and the symmetry subgroup.

\begin{proposition}[Yamaguchi and Tajima~\cite{SM:Yamaguchi-2026}]
For any states $\rho,\sigma\in\mathcal D(\mathcal H_S)$, the optimal asymptotic conversion rate under time-translation covariant operations is given by
\begin{align}
    R_{\mathrm{CO}}(\rho\to\sigma)
    =
    \begin{cases}
        \sup\left\{
        r\geq 0:
        \mathcal Q_\rho^q
        \ge r\mathcal Q_\sigma^q
        \quad\forall q\in[1/2,1]
        \right\},
        &
        \textnormal{if }\mathrm{Sym}_{\mathbb T}(\rho)
        \subseteq
        \mathrm{Sym}_{\mathbb T}(\sigma),
        \\[2mm]
        0, & \textnormal{otherwise}.
    \end{cases}
\end{align}
\end{proposition}

\section{Main result}\label{sec:main-result}
We study asymptotic state conversion between general quantum states $\rho$ and $\sigma$ under thermal operations. Our main result is the following exact formula for the optimal asymptotic conversion rate under thermal operations.

\begin{theorem}[Theorem 1 in the main text]\label{thm:main}
Let $S$ be a finite-dimensional quantum system. For any states $\rho,\sigma\in\mathcal D(\mathcal H_S)$, the optimal asymptotic conversion rate under thermal operations is given by
\begin{align}\label{eq:mainrate}
    R_{\mathrm{TO}}(\rho\to\sigma)
    =\min\left\{R_\mathrm{GPO}(\rho\to\sigma),R_{\mathrm{CO}}(\rho\to\sigma)\right\}.
\end{align}
\end{theorem}

Thus, the Gibbs-preserving condition and time-translation covariance jointly determine the optimal asymptotic conversion rate under thermal operations. In particular, the requirement of microscopic implementability imposes no additional constraint on the optimal conversion rate.

To prove Theorem~\ref{thm:main}, we need to establish both the converse and achievability bounds. The converse bound 
\begin{align}
    R_{\mathrm{TO}}(\rho\to\sigma)
    \leq
    \min\left\{
    R_{\mathrm{GPO}}(\rho\to\sigma),
    R_{\mathrm{CO}}(\rho\to\sigma)
    \right\}
\end{align}
follows directly from the fact that every thermal operation is both Gibbs-preserving and time-translation covariant. The nontrivial content of Theorem~\ref{thm:main} is that this upper bound can be attained under thermal operations. If the right-hand side of Eq.~\eqref{eq:mainrate} is zero, the upper bound already implies equality, since the zero rate is trivially achievable. If it is infinite, then $\sigma=\gamma_S$ and hence arbitrary finite rates are achievable by discarding the input and appending Gibbs states. It therefore remains to consider the case $0<\min\{R_{\mathrm{GPO}}(\rho\to\sigma),R_{\mathrm{CO}}(\rho\to\sigma)\}<\infty$. To establish achievability for this case, we construct a sequence of thermal operations that achieves an arbitrary rate $R$ satisfying
\begin{align}
    0<R<
    \min\left\{
    R_{\mathrm{GPO}}(\rho\to\sigma),
    R_{\mathrm{CO}}(\rho\to\sigma)
    \right\}.
\end{align}

We now outline the strategy of the achievability proof. The key idea is to implement a suitable covariant state conversion as a thermal operation. Since $R<R_{\mathrm{CO}}(\rho\to\sigma)$, there exists a sequence of covariant operations that approximately realizes the conversion $\rho^{\otimes n}\to\sigma^{\otimes\lfloor Rn\rfloor}$. To implement this conversion by thermal operations, however, we need to account for the work cost of the covariant operation. Our approach is to supply the required work using a catalyst initially prepared in a pure energy eigenstate. A crucial observation is that such catalysts can be removed under thermal operations in the vanishing-error setting, as we show in Section~\ref{sec:catalyst-elimination}. Thus, if we can implement the covariant conversion as a thermal operation while approximately restoring the catalyst to its initial state, we can subsequently remove the catalyst and obtain the desired conversion without any additional resources. Our proof therefore proceeds in two steps:
\begin{enumerate}
    \item \textbf{Removal of a catalyst in a pure energy eigenstate (Section~\ref{sec:catalyst-elimination}).}
    We establish a general catalyst-removal theorem for thermal operations, showing that any conversion $\rho_X\to\sigma_Y$ achievable with an approximate catalyst initially in a pure energy eigenstate can also be achieved approximately without a catalyst.

    \item \textbf{Achievability via catalytic state conversion (Section~\ref{sec:catalytic-conversion}).}
    We construct a thermal operation that realizes the conversion $\rho^{\otimes n}\otimes\ketbra{0}{0}_Q^{\otimes b_n} \to\sigma^{\otimes\lfloor Rn\rfloor}\otimes\ketbra{0}{0}_Q^{\otimes b_n}$ with vanishing error, where $\ketbra{0}{0}_Q^{\otimes b_n}$ is a pure energy eigenstate of a catalytic system $Q^{\otimes b_n}$. Combining this catalytic conversion with the catalyst-removal theorem, we obtain a non-catalytic thermal operation that implements the desired conversion $\rho^{\otimes n}\to \sigma^{\otimes\lfloor Rn\rfloor}$ with vanishing error.
\end{enumerate}

\section{Removal of a catalyst in a pure energy eigenstate}
\label{sec:catalyst-elimination}

In this section, we prove a general catalyst-removal theorem showing that approximate catalysts prepared in pure energy eigenstates can be removed under thermal operations in the vanishing-error setting.

\begin{theorem}[Lemma 2 in the main text]
\label{thm:catalyst-elimination}
Let $X$, $Y$, and $C$ be finite-dimensional quantum systems and let $\pi_C:=\ketbra{c}{c}$ be a pure energy eigenstate of $C$. Suppose that, for states $\rho_X\in\mathcal{D}(\mathcal{H}_X)$ and $\sigma_Y\in\mathcal{D}(\mathcal{H}_Y)$, there exists a thermal operation
$\mathcal{E}_\mathrm{cat}:\mathcal{B}(\mathcal{H}_X\otimes\mathcal{H}_C)
\to\mathcal{B}(\mathcal{H}_Y\otimes\mathcal{H}_C)$ satisfying
\begin{align}
     \dtr\!\left(
     \mathcal{E}_\mathrm{cat}(\rho_X\otimes\pi_C),
     \sigma_Y\otimes\pi_C
     \right)
     \leq \varepsilon.
     \label{eq:catalytic-conversion-assumption}
\end{align}
Then there exists a thermal operation
$\mathcal{E}:\mathcal{B}(\mathcal{H}_X)\to\mathcal{B}(\mathcal{H}_Y)$ such that
\begin{align}
     \dtr\!\left(\mathcal{E}(\rho_X),\sigma_Y\right)
     \leq \varepsilon+\sqrt{\varepsilon}.
     \label{eq:catalyst-elimination-bound}
\end{align}
\end{theorem}

\begin{proof}
We first consider the case $X=Y=:Z$. Since $\mathcal{E}_\mathrm{cat}$ is a thermal operation, there exist an auxiliary system $E$ in its Gibbs state $\gamma_E$ and a unitary $U$ such that
\begin{align}\label{eq:cat-thermal-operation}
    \mathcal{E}_\mathrm{cat}(\,\cdot\,)
    =\Tr_E\!\left[U(\,\cdot\,\otimes\gamma_E)U^\dagger\right],
    \qquad
    \left[U,H_Z+H_C+H_E\right]
    =0.
\end{align}
We define an operator $K$ on $\mathcal{H}_Z\otimes\mathcal{H}_E$ by
\begin{align}
    K
    :=(I_{ZE}\otimes\bra{c})
    U(I_{ZE}\otimes\ket{c}).
    \label{eq:K-definition}
\end{align}
By definition, we have $0\le K^\dagger K\leq I_{ZE}$. Moreover, since $\ket{c}$ is an energy eigenstate and $U$ is energy-conserving, $K$ also conserves the total energy:
\begin{align}\label{eq:K-energy-conservation}
    \left[K,H_Z+H_E\right]=0.
\end{align}
Using the polar decomposition of $K$, we obtain an energy-conserving unitary $V$ satisfying $K=VA$, where $A:=\sqrt{K^\dagger K}$. We define a thermal operation on $Z$ by
\begin{align}
    \mathcal{E}(\,\cdot\,)
    :=\Tr_E\!\left[
    V(\,\cdot\,\otimes\gamma_E)V^\dagger
    \right].
    \label{eq:catalyst-free-thermal-operation}
\end{align}
In what follows, we show that $\mathcal{E}$ satisfies the bound in Eq.~\eqref{eq:catalyst-elimination-bound}. Using the triangle inequality, we decompose the conversion error of $\mathcal{E}$ as
\begin{align}\label{eq:error-decomposition}
    \dtr\!\left(\mathcal{E}(\rho_Z),\sigma_Z\right)
    \le
    \frac{1}{2}\left\|\mathcal{E}\left(\rho_Z\right)- \widetilde{\mathcal{E}}(\rho_Z)\right\|_1
    +
    \frac{1}{2} \left\|\widetilde{\mathcal{E}}(\rho_Z)- \sigma_Z\right\|_1,
\end{align}
where $\widetilde{\mathcal{E}}(\,\cdot\,):=\Tr_E\!\left[K(\,\cdot\,\otimes\gamma_E)K^\dagger\right]$. We begin by estimating the first term on the right-hand side of Eq.~\eqref{eq:error-decomposition}. Using the monotonicity of the trace norm under partial trace and its unitary invariance, we have
\begin{align}
    \frac{1}{2}\left\|\mathcal{E}\left(\rho_Z\right)- \widetilde{\mathcal{E}}(\rho_Z)\right\|_1
    &\le
    \frac{1}{2}\left\|\rho_Z\otimes \gamma_E- A(\rho_Z\otimes \gamma_E)A^\dagger\right\|_1.
\end{align}
Since $0\le K^\dagger K\le I_{ZE}$, we have $0\le A \le I_{ZE}$. Hence, using the gentle measurement inequality, we can further bound this term as
\begin{align}
    \frac{1}{2}\left\|\rho_Z\otimes \gamma_E- A(\rho_Z\otimes \gamma_E)A^\dagger\right\|_1
    \le
    \sqrt{1-\Tr\!\left[A^2(\rho_Z\otimes \gamma_E)\right]}
    =
    \sqrt{
    1-\Tr\!\left[\widetilde{\mathcal{E}}(\rho_Z)\right]
    }.
\end{align}
By the definition of $K$ in Eq.~\eqref{eq:K-definition}, we have
\begin{align}
    \left(I_Z\otimes\pi_C\right)
    \mathcal{E}_{\mathrm{cat}}
    \left(\rho_Z\otimes\pi_C\right)
    \left(I_Z\otimes\pi_C\right)
    =
    \widetilde{\mathcal{E}}(\rho_Z)\otimes\pi_C.
    \label{eq:projected-catalytic-conversion}
\end{align}
Using this relation, we get
\begin{align}
    1-\Tr\!\left[\widetilde{\mathcal{E}}(\rho_Z)\right]
    &=
    \Tr\left[
    \left(I_Z\otimes\pi_C\right)
    \left(
    \sigma_Z\otimes\pi_C
    -
    \mathcal{E}_{\mathrm{cat}}
    \left(\rho_Z\otimes\pi_C\right)
    \right)
    \right]
    \nonumber\\
    &\le
    \dtr\left(
    \mathcal{E}_{\mathrm{cat}}
    \left(\rho_Z\otimes\pi_C\right),
    \sigma_Z\otimes\pi_C
    \right)
    \nonumber\\
    &\le
    \varepsilon.
\end{align}
Therefore, we obtain
\begin{align}
    \frac{1}{2}\left\|
    \mathcal{E}\left(\rho_Z\right)-
    \widetilde{\mathcal{E}}\left(\rho_Z\right)
    \right\|_1
    \leq
    \sqrt{\varepsilon}.
    \label{eq:first-term-bound}
\end{align}
We next estimate the second term on the right-hand side of Eq.~\eqref{eq:error-decomposition}. Using Eq.~\eqref{eq:projected-catalytic-conversion}, we obtain
\begin{align}
    \frac{1}{2} \left\|\widetilde{\mathcal{E}}(\rho_Z)- \sigma_Z\right\|_1
    &=
    \frac{1}{2}
    \left\|
    \left(I_Z\otimes\pi_C\right)
    \left(\mathcal{E}_{\mathrm{cat}}
    \left(\rho_Z\otimes\pi_C\right)
    -
    \sigma_Z\otimes\pi_C\right)
    \left(I_Z\otimes\pi_C\right)
    \right\|_1
    \notag\\
    &\le
    \dtr\left(
    \mathcal{E}_{\mathrm{cat}}
    \left(\rho_Z\otimes\pi_C\right),
    \sigma_Z\otimes\pi_C
    \right)
    \notag\\
    &\leq
    \varepsilon.
    \label{eq:second-term-bound}
\end{align}
Substituting Eqs.~\eqref{eq:first-term-bound} and \eqref{eq:second-term-bound} into Eq.~\eqref{eq:error-decomposition}, we obtain
\begin{align}
    \dtr\left(
    \mathcal{E}(\rho_Z),
    \sigma_Z
    \right)
    \leq
    \varepsilon+\sqrt{\varepsilon},
\end{align}
which proves Eq.~\eqref{eq:catalyst-elimination-bound} for the case $X=Y$.

For the case $X\neq Y$, we apply the result for the case of identical input and output systems to states $\rho_X\otimes \gamma_Y$ and $\gamma_X\otimes \sigma_Y$ on $XY$. Since appending Gibbs states and discarding subsystems are thermal operations, the monotonicity of trace distance under partial trace implies the existence of a thermal operation that converts $\rho_X$ to $\sigma_Y$ with an error bounded by $\varepsilon+\sqrt{\varepsilon}$. This completes the proof of Theorem~\ref{thm:catalyst-elimination}.
\end{proof}

\section{Achievability via catalytic state conversion}\label{sec:catalytic-conversion}

By Theorem~\ref{thm:catalyst-elimination}, to prove the achievability part of the main theorem, it suffices to construct a thermal operation that implements the desired  conversion with the aid of a catalyst in a pure energy eigenstate. In this section, we construct a sequence of thermal operations that realizes such a catalytic conversion with vanishing error.

We first introduce the catalytic system. Let $Q$ be a qubit system with zero Hamiltonian. For each $n$, we take the catalytic system to be $B_n=Q^{\otimes b_n}$, where $b_n$ will be specified later in Eq.~\eqref{eq:b_n-def}. Its Gibbs state is maximally mixed: $\gamma_{B_n}=I_{B_n}/2^{b_n}$. This zero-Hamiltonian system $B_n$ is called an information battery~\cite{SM:Faist-2015, SM:Faist-2021}, which stores nonequilibrium free energy entirely as its purity. We use the pure energy eigenstate $\ketbra{0}{0}_Q^{\otimes b_n}$ catalytically to assist the conversion.

The following proposition guarantees that the desired catalytic conversion is implementable by thermal operations.

\begin{proposition}\label{prop:block-conversion}
    For any fixed conversion rate $R$ satisfying
    \begin{align}
        0<R<\min\left\{R_\mathrm{GPO}(\rho\to\sigma), R_\mathrm{CO}(\rho\to\sigma)\right\},
    \end{align}
    there exist sequences of thermal operations $\{\mathcal{E}_n:\mathcal{B}(\mathcal{H}_S^{\otimes n} \otimes \mathcal{H}_{B_n})\to \mathcal{B}(\mathcal{H}_S^{\otimes \lfloor Rn\rfloor} \otimes \mathcal{H}_{B_n})\}$ and nonnegative integers $\{b_n\}$ such that 
    \begin{align}
        \lim_{n\to\infty}
        \dtr\left(\mathcal{E}_n\left(\rho^{\otimes n}\otimes \ketbra{0}{0}_Q^{\otimes b_n}\right), \sigma^{\otimes \lfloor Rn \rfloor}\otimes \ketbra{0}{0}_Q^{\otimes b_n}\right)
        =0.
    \end{align}
\end{proposition}

We now outline the catalytic conversion protocol used to prove Proposition~\ref{prop:block-conversion}. Let
$m_n:=\lfloor Rn\rfloor$ be the number of output copies. Since the conversion rate is strictly below $R_{\mathrm{CO}}(\rho\to\sigma)$, there exists a covariant channel that approximately converts $\rho^{\otimes n}$ into $\sigma^{\otimes m_n}$. Taking a covariant Stinespring dilation of this channel, we obtain an ancillary system $E_n$ and an energy-conserving unitary $U_n$ acting on the system and the ancilla. To implement this covariant channel as a thermal operation, we use the information battery $B_n$ in the state $\ketbra{0}{0}_Q^{\otimes b_n}$ to prepare the required initial state of $E_n$. We then apply the energy-conserving unitary obtained from the dilation. By construction, the resulting reduced state of the system is already close to $\sigma^{\otimes m_n}$.

At this point, however, the information battery $B_n$ has been discharged and needs to be restored to its original state $\ketbra{0}{0}_Q^{\otimes b_n}$. The key observation is that, after the unitary evolution, the output ancilla $E_n'$ is generally out of equilibrium and correlated with the output system, and simply discarding the ancilla would waste these nonequilibrium resources. Instead, we exploit these resources to restore the information battery. To this end, we employ a method called conditional erasure~\cite{SM:Faist-2021}, which thermalizes the ancilla $E_n'$ and decouples it from the output system, while recovering the corresponding nonequilibrium free energy in the information battery. This allows us to approximately restore the information battery to its initial state $\ketbra{0}{0}_Q^{\otimes b_n}$ while preserving the desired output state. The resulting thermal operation therefore approximately realizes the catalytic conversion $\rho^{\otimes n}\otimes\ketbra{0}{0}_Q^{\otimes b_n}\to\sigma^{\otimes m_n}\otimes\ketbra{0}{0}_Q^{\otimes b_n}$.

The proof is organized as follows. In Section~\ref{sec:cov}, we use the condition $R<R_{\mathrm{CO}}(\rho\to\sigma)$ to choose a covariant channel that approximately realizes the conversion $\rho^{\otimes n}\to\sigma^{\otimes m_n}$. We then introduce an energy-conserving Stinespring dilation of this channel and show that the initial ancilla state can be prepared using the information battery. In Section~\ref{sec:erasure}, we adapt the result of Ref.~\cite{SM:Faist-2021} on conditional erasure to our setting and establish the existence of the required energy-conserving test. In Section~\ref{sec:recovery}, we combine the results of the preceding sections to show that the desired catalytic conversion is possible with vanishing error, thereby proving Proposition~\ref{prop:block-conversion}. We then combine this proposition with the catalyst-removal theorem to complete the proof of the achievability part of Theorem~\ref{thm:main}. Some of the technical proofs are provided in Section~\ref{sec:technical-proofs}.

\subsection{Covariant channel and preparation of the initial ancilla state}\label{sec:cov}

We set the number of output copies to $m_n:=\lfloor Rn\rfloor$. Since we have fixed a conversion rate $R$ satisfying $R<R_\mathrm{CO}(\rho\to\sigma)$, there exists a sequence of covariant operations that converts $\rho^{\otimes n}$ to $\sigma^{\otimes m_n}$ with vanishing error. Moreover, we can choose the covariant operation so that its output is bounded from above by a suitable multiple of the Gibbs state. This operator inequality plays an important role in the recharging process of the information battery. The following proposition guarantees the existence of such a covariant channel. The proof of Proposition~\ref{prop:cov-bound} is given in Section~\ref{sec:proof-cov-bound}.

\begin{proposition}\label{prop:cov-bound}
    For any fixed rate $R$ satisfying $0<R<R_\mathrm{CO}(\rho\to\sigma)$ and $m_n=\lfloor Rn\rfloor$, there exists a sequence of time-translation covariant operations $\{\Lambda_n:\mathcal{B}(\mathcal{H}_S^{\otimes n})\to\mathcal{B}(\mathcal{H}_S^{\otimes m_n})\}$ such that 
    \begin{align}\label{eq:Lambda-convergence}
        \lim_{n\to\infty}\dtr (\Lambda_n (\rho^{\otimes n}), \sigma^{\otimes  m_n})=0
    \end{align}
    and 
    \begin{align}\label{eq:operator-bound}
        \Lambda_n (\rho^{\otimes n}) \le e^{ m_n D(\sigma\|\gamma_S) + o(n)}\gamma_S^{\otimes m_n}.
    \end{align}
\end{proposition}

We now take a Stinespring dilation of $\Lambda_n$. Since $\Lambda_n$ is covariant, there exist auxiliary systems $E_n$ and $E_n'$ and an energy-conserving unitary $U_n$ on the common Hilbert space $\mathcal{H}_S^{\otimes n}\otimes \mathcal{H}_{E_n}=\mathcal{H}_S^{\otimes m_n}\otimes \mathcal{H}_{E_n'}$ such that~\cite{SM:Marvian-2020}
\begin{align}\label{eq:dilation}
    \Lambda_n(\,\cdot\,)=\Tr_{E_n'}[U_n(\,\cdot\,\otimes\ketbra{0}{0}_{E_n})U_n^\dagger],\qquad
    [U_n,H_{S}^{(n)}+H_{E_n}]=0.
\end{align}
Here, $\ket{0}_{E_n}$ is an energy eigenstate of $E_n$ with energy zero. By suitably enlarging the auxiliary systems, we may choose the total input and output Hamiltonians to be identical: $H_S^{(n)}+H_{E_n}=H_S^{(m_n)}+H_{E_n'}$.

We next show that the initial ancilla state $\ketbra{0}{0}_{E_n}$ required for implementing the covariant channel $\Lambda_n$ can be prepared by consuming $b_n$ pure qubits $\ketbra{0}{0}_Q^{\otimes b_n}$ of the information battery. We use the fact that, in the single-shot regime, state convertibility under thermal operations for energy-diagonal states is completely characterized by thermo-majorization. To formulate this criterion precisely, we first recall the definition of thermo-majorization. 

Let $\omega\in\mathcal{D}(\mathcal{H}_X)$ be an energy-diagonal state, i.e., $[\omega,H_X]=0$. We denote its eigenvalue vector by $p=(p_1,\ldots,p_{d_X})$, where $E_i$ is the energy associated with $p_i$ and $d_X:= \dim \mathcal{H}_X$. The corresponding Gibbs distribution at inverse temperature $\beta$ is $g=(g_1, g_2, \ldots, g_{d_X}) = (e^{-\beta E_1}/Z_X, e^{-\beta E_2}/Z_X, \ldots, e^{-\beta E_{d_X}}/Z_X)$, where $Z_X:=\sum_{i=1}^{d_X}e^{-\beta E_i}$ is the partition function. Let $\tau$ be a permutation that arranges the ratios $p_i/g_i$ in nonincreasing order:
\begin{align}
    \frac{p_{\tau(1)}}{g_{\tau(1)}}
    \ge
    \frac{p_{\tau(2)}}{g_{\tau(2)}}
    \ge\cdots\ge
    \frac{p_{\tau(d_X)}}{g_{\tau(d_X)}}.
\end{align}
The thermo-majorization curve of $\omega$ is the piecewise-linear curve connecting the points
\begin{align}
    (0,0)
    \quad\text{and}\quad
    \left(
    \sum_{i=1}^{m}g_{\tau(i)},\,
    \sum_{i=1}^{m}p_{\tau(i)}
    \right),
    \qquad
    m=1,\ldots,d_X.
\end{align}

For two energy-diagonal states $\omega_1$ and $\omega_2$ on $X$, we say that $\omega_1$ thermo-majorizes $\omega_2$, written as $\omega_1\succ_\beta\omega_2$, if the thermo-majorization curve of $\omega_1$ lies nowhere below that of $\omega_2$. This condition is necessary and sufficient for $\omega_1$ to be transformed into $\omega_2$ with arbitrary accuracy using thermal operations~\cite{SM:Horodecki-2013, SM:Scharlau-2018, SM:Shiraishi-2020}, as stated in the following proposition.

\begin{proposition}[Horodecki and Oppenheim~\cite{SM:Horodecki-2013}, Scharlau and M\"uller~\cite{SM:Scharlau-2018}, Shiraishi~\cite{SM:Shiraishi-2020}]\label{prop:thermo-majorization}
    Let $\omega_1, \omega_2\in \mathcal{D}(\mathcal{H}_X)$ be energy-diagonal states, i.e., $[\omega_1, H_X] = [\omega_2, H_X] = 0$. Then, the following conditions are equivalent.
    \begin{enumerate}
        \item $\omega_1 \succ_\beta\omega_2$.
        \item For any $\varepsilon>0$, there exists a thermal operation $\mathcal{T}$ such that $\dtr(\mathcal{T}(\omega_1), \omega_2)<\varepsilon$.
    \end{enumerate}
\end{proposition}

We apply this criterion to the state conversion $\ketbra{0}{0}_Q^{\otimes b_n}\otimes \gamma_{E_n}\to\gamma_{B_n}\otimes \ketbra{0}{0}_{E_n}$. We set the number $b_n$ of qubits in the information battery $B_n$ to
\begin{align}\label{eq:b_n-def}
    b_n
    =
    \left\lceil
    \frac{\log Z_{E_n}}{\log 2}
    \right\rceil,
\end{align}
where $Z_{E_n}:= \Tr \left[ e^{-\beta H_{E_n}}\right]$ is the partition function. With this choice of $b_n$, it follows directly from the thermo-majorization criterion that the ancilla state $\ketbra{0}{0}_{E_n}$ can be prepared from $\ketbra{0}{0}_Q^{\otimes b_n}$, as stated in the following lemma.
\begin{lemma}\label{lem:auxiliary-preparation}
    For a qubit $Q$ with a trivial Hamiltonian and the integer $b_n$ defined in Eq.~\eqref{eq:b_n-def}, there exists a sequence of thermal operations $\{\mathcal{T}_n:\mathcal{B}(\mathcal{H}_{B_n}\otimes \mathcal{H}_{E_n})\to\mathcal{B}(\mathcal{H}_{B_n}\otimes \mathcal{H}_{E_n})\}$ such that
    \begin{align}\label{eq:auxiliary-preparation}
        \lim_{n\to\infty}\dtr 
        \left(\mathcal{T}_n\left(\ketbra{0}{0}_Q^{\otimes b_n}\otimes\gamma_{E_n}\right), \gamma_{B_n}\otimes\ketbra{0}{0}_{E_n}\right)=0.
    \end{align}
\end{lemma}

\begin{proof}
The thermo-majorization curves of $\ketbra{0}{0}_Q^{\otimes b_n}\otimes \gamma_{E_n}$ and $\gamma_{B_n}\otimes \ketbra{0}{0}_{E_n}$ are
\begin{align}
    \min\{2^{b_n} t,1\},\qquad \min\{Z_{E_n}t,1\},\qquad 0\le t\le1,
\end{align}
where $Z_{E_n}$ is the partition function of $E_n$. By Eq.~\eqref{eq:b_n-def}, we have $2^{b_n}\geq Z_{E_n}$. Therefore, the thermo-majorization curve of $\ketbra{0}{0}_Q^{\otimes b_n}\otimes\gamma_{E_n}$ lies nowhere below that of $\gamma_{B_n}\otimes\ketbra{0}{0}_{E_n}$, and hence
\begin{align}
    \ketbra{0}{0}_Q^{\otimes b_n}\otimes\gamma_{E_n}
    \succ_\beta
    \gamma_{B_n}\otimes\ketbra{0}{0}_{E_n}.
\end{align}
Thus, by Proposition~\ref{prop:thermo-majorization}, for every $\varepsilon_n>0$, there exists a thermal operation $\mathcal{T}_n$ such that
\begin{align}
    \dtr(\mathcal{T}_n(\ketbra{0}{0}_Q^{\otimes b_n}\otimes\gamma_{E_n}), \gamma_{B_n}\otimes\ketbra{0}{0}_{E_n})\le \varepsilon_n.
\end{align}
Taking, for example, $\varepsilon_n=1/n$, we obtain Eq.~\eqref{eq:auxiliary-preparation}.
\end{proof}

\subsection{Thermal implementation of conditional erasure}
\label{sec:erasure}

\begin{figure}[t]
    \centering
    \includegraphics[width=0.6\columnwidth]
        {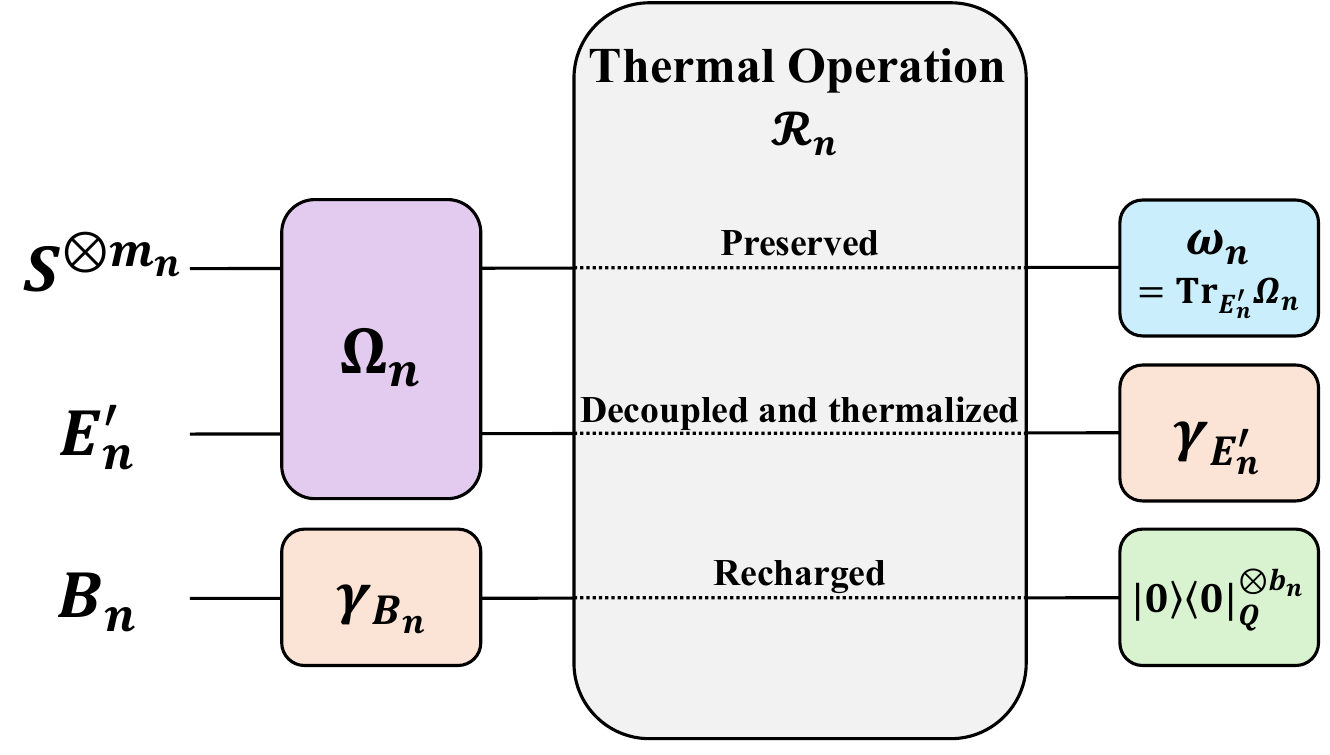}
    \caption{
    \textbf{Transformation realized by conditional erasure.}
    The thermal operation $\mathcal{R}_n$ thermalizes $E_n'$ and decouples it from $S^{\otimes m_n}$, while preserving the marginal state $\omega_n=\operatorname{Tr}_{E_n'}\Omega_n$. At the same time, it recharges $B_n$ from $\gamma_{B_n}$ to $\ketbra{0}{0}_Q^{\otimes b_n}$. The overall transformation is achieved with vanishing error as $n\to\infty$.
    }
    \label{fig:conditional-erasure}
\end{figure}

Starting from the initial state $\rho^{\otimes n}\otimes\ketbra{0}{0}_Q^{\otimes b_n}$, we first prepare the state $\ketbra{0}{0}_{E_n}$ by consuming $b_n$ pure qubits of the information battery. Then we apply the energy-conserving unitary $U_n$ implementing the covariant channel $\Lambda_n$. The resulting state on $S^{\otimes m_n}E_n'$ is close to
\begin{align}\label{eq:Omega}
    \Omega_n
    :=
    U_n\left(\rho^{\otimes n}\otimes\ketbra{0}{0}_{E_n}\right)U_n^\dagger.
\end{align}
By construction, the reduced state $\omega_n:=\Tr_{E_n'}\Omega_n=\Lambda_n(\rho^{\otimes n})$ on $S^{\otimes m_n}$ is already close to the desired output: $\lim_{n\to\infty}\dtr(\omega_n,\sigma^{\otimes m_n})=0$. We now restore the information battery to its original pure state $\ketbra{0}{0}_Q^{\otimes b_n}$ using the nonequilibrium free energy of $\Omega_n$, while leaving the reduced state $\omega_n$ on $S^{\otimes m_n}$ approximately unchanged. Specifically, our goal is to implement the transformation $\Omega_n\to\omega_n\otimes\gamma_{E_n'}$ on $S^{\otimes m_n}E_n'$ and $\gamma_{B_n} \to \ketbra{0}{0}_Q^{\otimes b_n}$ on $B_n$ (FIG.~\ref{fig:conditional-erasure}). To implement this recovery process, we use a result on thermal implementation of conditional erasure established in Ref.~\cite{SM:Faist-2021}, stated in the following proposition.

\begin{proposition}[Proposition~7.1 of Faist, Berta, and Brand\~ao~\cite{SM:Faist-2021}]\label{prop:FBB-original}
    Let $M\ge1$ be an integer, and let $B$ and $Q$ be zero-Hamiltonian systems with $\dim B = M$ and $\dim Q = 2$, respectively. We denote pure states on $B$ and $Q$ as $\ketbra{0}{0}_B$ and $\ketbra{0}{0}_Q$, respectively. Let $\mathcal S$ be a set of states in $\mathcal{D}(\mathcal H_X\otimes\mathcal H_Y)$. Suppose that an operator $P$ on $\mathcal H_X\otimes\mathcal H_Y$ satisfies $0\le P\le I$ and $[P,H_X+H_Y]=0$, and that for every $\rho_{XY}\in\mathcal S$,
    \begin{align}
        \Tr[P\rho_{XY}]&\ge1-\chi,
        \qquad
        \Tr[P(\rho_X\otimes\gamma_Y)]\le\frac{\chi'}{M},
    \end{align}
    where $\chi, \chi'\ge 0$. Then there exists a thermal operation $\mathcal R_{XYBQ}$ such that the completely positive, trace-nonincreasing map on $XY$
    \begin{align}
        \mathcal T(\,\cdot\,)
        :=
        \bra{0}_B\bra{0}_Q
        \mathcal R_{XYBQ}\left(\,\cdot\,\otimes\frac{I_B}{M}\otimes \ketbra{0}{0}_Q\right)
        \ket{0}_B\ket{0}_Q
    \end{align}
    satisfies
    \begin{align}\label{eq:FBBfidelity}
    F\left(
    (\mathcal T\otimes\mathrm{id}_R)(\rho_{XYR}),
    \rho_{XR}\otimes\gamma_Y
    \right)
    \ge1-(2\chi+4\chi')
    \end{align}
    for every purification $\rho_{XYR}$ of a state in the convex hull of $\mathcal S$, where $\rho_{XR}:=\Tr_Y\rho_{XYR}$. Here, $F(A,B):=\left\|\sqrt A\sqrt B\right\|_1$ denotes the fidelity.
\end{proposition}

This proposition shows that, if $\rho_{XY}$ and $\rho_X\otimes\gamma_Y$ can be reliably distinguished by an energy-conserving test, then a thermal operation can approximately bring $Y$ to its Gibbs state while preserving the state of $X$, and, at the same time, the corresponding nonequilibrium resource is stored as purity in the information battery $B$. The amount of recoverable nonequilibrium free energy is determined by the distinguishability of $\rho_{XY}$ and $\rho_X\otimes\gamma_Y$ through the parameter $M$.

For later use, we reformulate Proposition~\ref{prop:FBB-original} in a form tailored to our protocol. It specializes the proposition to a single input state, removes the auxiliary qubit $Q$ using the catalyst-removal theorem, and  expresses the error of the thermal operation in terms of trace distance.

\begin{corollary}\label{coro:FBB}
    Let $M\ge 1$ be an integer, and let $B$ be an $M$-dimensional system with a zero Hamiltonian and $\ketbra{0}{0}_B$ be a pure state on $B$. Let $\rho_{XY}\in\mathcal D(\mathcal H_X\otimes\mathcal H_Y)$ be a state. Suppose that an operator $P$ on $\mathcal H_X\otimes\mathcal H_Y$ satisfies $0\le P\le I$ and $[P,H_X+H_Y]=0$, and
    \begin{align}
        \Tr[P\rho_{XY}]&\ge1-\chi,\qquad
        \Tr[P(\rho_X\otimes\gamma_Y)]\le\frac{\chi'}{M},
    \end{align}
    where $\chi, \chi'\ge 0$. Then there exists a thermal operation $\mathcal E_{XYB}$ such that
    \begin{align}\label{eq:FBBphysical}
        \dtr
        \left(
        \mathcal E_{XYB}\left(\rho_{XY}\otimes \frac{I_B}{M}\right),
        \rho_X\otimes\gamma_Y\otimes\ketbra{0}{0}_B
        \right)
        \le \varepsilon + \sqrt{\varepsilon},
    \end{align}
    where $\varepsilon=\sqrt{4\chi+8\chi'}$.
\end{corollary}

\begin{proof}
If $2\chi+4\chi'>1$, the bound in Eq.~\eqref{eq:FBBphysical} is trivial. In the following, we assume $2\chi+4\chi'\le1$. We apply Proposition~\ref{prop:FBB-original} to the singleton set $\mathcal S=\{\rho_{XY}\}$. Taking the partial trace over the reference system in Eq.~\eqref{eq:FBBfidelity} and using the monotonicity of fidelity, we obtain
\begin{align}\label{eq:T-fidelity}
    F\left(
    \mathcal T(\rho_{XY}),
    \rho_X\otimes\gamma_Y
    \right)
    \ge1-(2\chi+4\chi').
\end{align}
Since the target battery state is pure, we have
\begin{align}\label{eq:R-fidelity}
    F\left(
    \mathcal{T}(\rho_{XY}),
    \rho_X\otimes\gamma_Y
    \right)
    =
    F\left(
    \mathcal{R}_{XYBQ}\left(\rho_{XY}\otimes \frac{I_B}{M}\otimes \ketbra{0}{0}_Q\right),
    \rho_X\otimes\gamma_Y\otimes\ketbra{0}{0}_B\otimes \ketbra{0}{0}_Q
    \right).
\end{align}
Using Eqs.~\eqref{eq:T-fidelity},~\eqref{eq:R-fidelity}, and the Fuchs--van de Graaf inequality, we obtain
\begin{align}
    &\dtr\left(\mathcal{R}_{XYBQ}\left(\rho_{XY}\otimes \frac{I_B}{M}\otimes \ketbra{0}{0}_Q\right),
    \rho_X\otimes\gamma_Y\otimes\ketbra{0}{0}_B\otimes \ketbra{0}{0}_Q
    \right)\nonumber\\
    &\le
    \sqrt{1-
    F\left(
    \mathcal{R}_{XYBQ}\left(\rho_{XY}\otimes \frac{I_B}{M}\otimes \ketbra{0}{0}_Q\right),
    \rho_X\otimes\gamma_Y\otimes\ketbra{0}{0}_B\otimes \ketbra{0}{0}_Q
    \right)^2}\nonumber\\
    &\le
    \sqrt{1-\left(1-(2\chi+4\chi')\right)^2}\nonumber\\
    &\le\sqrt{4\chi+8\chi'}.
\end{align}
Applying Theorem~\ref{thm:catalyst-elimination} with $XYB$ as both the input and output system and $Q$ as the catalyst, we obtain a thermal operation $\mathcal{E}_{XYB}$ satisfying Eq.~\eqref{eq:FBBphysical}.
\end{proof}

In our setting, we need to preserve the reduced state on $S^{\otimes m_n}$, thermalize $E_n'$, and restore the information battery $B_n$ to its original state $\ketbra{0}{0}_Q^{\otimes b_n}$.
By Corollary~\ref{coro:FBB}, applied to $\rho_{XY}=\Omega_n$ with
$X=S^{\otimes m_n}$, $Y=E_n'$, and $B=B_n$, it suffices to construct a sequence of energy-conserving tests $P_n$ satisfying
\begin{align}
    \lim_{n\to\infty}\Tr[P_n\Omega_n]=1,\qquad
    \lim_{n\to\infty}
    2^{b_n}\Tr[P_n(\omega_n\otimes\gamma_{E_n'})]=0. 
\end{align}
The existence of such tests is established by the following lemma, whose proof is deferred to Section~\ref{sec:test-proof}.

\begin{lemma}\label{lem:conditional-erasure-test}
Let $\Omega_n$ be as defined in Eq.~\eqref{eq:Omega}, and $\omega_n:=\Tr_{E_n'}\Omega_n$. For every fixed $\delta>0$, there exists a sequence of operators $\{P_n\}$ on $\mathcal{H}_{S}^{\otimes m_n}\otimes\mathcal{H}_{E_n'}$ satisfying
\begin{align}\label{eq:test-condition}
    0\le P_n\le I,
    \qquad
    [P_n,H_{S}^{(m_n)}+H_{E_n'}]=0,
\end{align}
such that
\begin{align}\label{eq:test-type-I-bound}
    \lim_{n\to\infty}\Tr[P_n\Omega_n]=1
\end{align}
and
\begin{align}\label{eq:test-type-II-bound}
    \Tr\!\left[
        P_n(\omega_n\otimes\gamma_{E_n'})
    \right]
    \le
    \frac{1}{Z_{E_n}}
    \exp\!\left[
        -n\left(D(\rho\|\gamma_S)-\delta\right)
        +m_nD(\sigma\|\gamma_S)
        +r_n
    \right],
\end{align}
where $m_n=\lfloor Rn\rfloor$ and $r_n=o(n)$.
\end{lemma}

\subsection{Completion of the achievability proof}\label{sec:recovery}
In this subsection, we complete the achievability proof of Theorem~\ref{thm:main}. We first combine the preceding constructions to establish the desired catalytic conversion.

\begin{proof}[Proof of Proposition~\ref{prop:block-conversion}]
By the free-energy bound $R<R_\mathrm{GPO}(\rho\to\sigma)=\dfrac{D(\rho\|\gamma_S)}{D(\sigma\|\gamma_S)}$, we can choose $\delta>0$ such that
\begin{align}\label{eq:choice-delta-recovery}
    D(\rho\Vert\gamma_S)-R D(\sigma\Vert\gamma_S)-\delta>0.
\end{align}
Let $P_n$ be the test constructed in Lemma~\ref{lem:conditional-erasure-test}, and define
\begin{align}
    \chi_n
    &:=
    1-\Tr[P_n\Omega_n],
    \\
    \chi_n'
    &:=
    \frac{2^{b_n}}{Z_{E_n}}
    \exp\!\left[
        -n\left(D(\rho\|\gamma_S)-\delta\right)
        +m_n D(\sigma\|\gamma_S)
        +r_n
    \right],
\end{align}
where $r_n = o(n)$. Lemma~\ref{lem:conditional-erasure-test} gives
\begin{align}
    \Tr[P_n\Omega_n]\ge1-\chi_n,
    \qquad
    \Tr\!\left[
        P_n(\omega_n\otimes\gamma_{E_n'})
    \right]
    \le\frac{\chi_n'}{2^{b_n}}.
\end{align}
By construction, we have 
$\lim_{n\to\infty}\chi_n=0$. Moreover, Eq.~\eqref{eq:b_n-def} implies that $2^{b_n}/Z_{E_n}<2$. Together with Eq.~\eqref{eq:choice-delta-recovery}, this yields $\lim_{n\to\infty}\chi_n'=0$. We now apply Corollary~\ref{coro:FBB} with
\begin{align}
    X=S^{\otimes m_n},
    \qquad
    Y=E_n',
    \qquad
    B=B_n,
    \qquad
    \rho_{XY}=\Omega_n,
    \qquad
    M=2^{b_n}.
\end{align}
It follows that there exists a sequence of thermal operations $\{\mathcal R_n\}$ on $S^{\otimes m_n} E_n' B_n$ such that
\begin{align}\label{eq:conditional-erasure-asymptotic}
    \lim_{n\to\infty}
    \dtr\!\left(
    \mathcal{R}_n(\Omega_n\otimes\gamma_{B_n}),\omega_n\otimes\gamma_{E_n'}\otimes\ketbra{0}{0}_Q^{\otimes b_n}
    \right)
    =0.
\end{align}

It remains to combine the preceding operations. For clarity, we describe the output state of each step without explicitly accounting for approximation errors. Starting from $\rho^{\otimes n}\otimes\ketbra{0}{0}_Q^{\otimes b_n}$, we append the Gibbs state $\gamma_{E_n}$ and apply the thermal operation $\mathcal T_n$ of Lemma~\ref{lem:auxiliary-preparation} to $B_nE_n$ to prepare $\rho^{\otimes n}\otimes\ketbra{0}{0}_{E_n}\otimes\gamma_{B_n}$. We then apply the energy-conserving unitary $U_n$ to $S^{\otimes n}E_n$ to obtain $\Omega_n\otimes\gamma_{B_n}$. Finally, we apply $\mathcal{R}_n$ to perform conditional erasure and obtain $\omega_n\otimes\gamma_{E_n'}\otimes\ketbra{0}{0}_Q^{\otimes b_n}$. By discarding $E_n'$, we obtain a state close to $\sigma^{\otimes m_n}\otimes\ketbra{0}{0}_Q^{\otimes b_n}$. 

Since thermal operations are closed under composition, the overall protocol is itself a thermal operation. Moreover, the error of each step vanishes as $n\to\infty$ and hence so does the total error. This completes the proof of Proposition~\ref{prop:block-conversion}.

\end{proof}

Combining the catalytic conversion established above with the catalyst-removal theorem, we now prove the achievability part of Theorem~\ref{thm:main}.

\begin{proof}[Proof of the achievability part of Theorem~\ref{thm:main}]
By Proposition~\ref{prop:block-conversion}, for any conversion rate $R$ satisfying
\begin{align}
    0<R<\min \left\{
    R_\mathrm{GPO}(\rho\to\sigma), R_\mathrm{CO}(\rho\to\sigma)
    \right\},
\end{align}
there exists a sequence of thermal operations that implements the catalytic conversion $\rho^{\otimes n}\otimes \ketbra{0}{0}_Q^{\otimes b_n}\to \sigma^{\otimes\lfloor Rn \rfloor}\otimes \ketbra{0}{0}_Q^{\otimes b_n}$ with vanishing error, where $\ketbra{0}{0}_Q^{\otimes b_n}$ is a pure energy eigenstate of the information battery $B_n$. Applying Theorem~\ref{thm:catalyst-elimination} with $X=S^{\otimes n}, Y=S^{\otimes\lfloor Rn \rfloor}$, and $C=B_n$, we conclude that there exists a sequence of thermal operations $\{\mathcal{E}_n\}$ such that 
\begin{align}
    \lim_{n\to\infty}\dtr \left(\mathcal{E}_n(\rho^{\otimes n}),\sigma^{\otimes\lfloor Rn \rfloor}\right)
    =0.
\end{align}
This completes the proof of the achievability part of Theorem~\ref{thm:main}.

\end{proof}

\subsection{Technical proofs}\label{sec:technical-proofs}

\subsubsection{Proof of Proposition~\ref{prop:cov-bound}}
\label{sec:proof-cov-bound}

Here we prove Proposition~\ref{prop:cov-bound}. We use an asymptotic property of the smoothed max-relative entropy. We begin by introducing the necessary definitions. For two states $\omega_1, \omega_2 \in \mathcal{D}(\mathcal{H}_X)$, the max-relative entropy of $\omega_1$ with respect to $\omega_2$ is defined as
\begin{equation}
    D_{\max}(\omega_1\|\omega_2)
    :=
    \inf\left\{
        \lambda\in\mathbb{R}
        \,|\,
        \omega_1\leq e^{\lambda}\omega_2
    \right\}.
\end{equation}
For a parameter $0\le\varepsilon\le1$, we define the $\varepsilon$-smoothed max-relative entropy by
\begin{equation}
    D_{\max}^{\varepsilon}(\omega_1\|\omega_2)
    :=
    \inf_{\widetilde{\omega}_1\in\mathcal{B}_{\varepsilon}(\omega_1)}
    D_{\max}(\widetilde{\omega}_1\|\omega_2),
\end{equation}
where
\begin{equation}
    \mathcal{B}_{\varepsilon}(\omega)
    :=
    \left\{
        \widetilde{\omega}\in\mathcal{D}(\mathcal{H}_X)
        \,|\,
        \sqrt{1-F(\widetilde\omega,\omega)^2}\le\varepsilon
    \right\}
\end{equation}
with $F(\,\cdot\,,\,\cdot\,)$ denoting the fidelity. The smoothed max-relative entropy satisfies the following asymptotic property.

\begin{proposition}[Upper bound in Theorem 14 of Datta et al.~\cite{SM:Datta-2013}]\label{prop:Dmax-asymptotic}
    Let $\omega_1,\omega_2\in\mathcal{D}(\mathcal{H}_X)$ satisfy  $\operatorname{supp}\omega_1\subseteq\operatorname{supp}\omega_2$, where $\operatorname{supp}A$ denotes the support of $A$. Then for every $n\in\mathbb{N}$ and $0<\varepsilon<1$, we have
    \begin{equation}
        D_{\max}^{\varepsilon}
        \left(
            \omega_1^{\otimes n}
            \middle\Vert
            \omega_2^{\otimes n}
        \right)
        \leq
        nD(\omega_1\Vert\omega_2)
        +
        C\sqrt{n}
        \log\left(1-\sqrt{1-\varepsilon^2}\right)^{-1},
        \label{eq:smooth-max-upper-bound}
    \end{equation}  
    where $C>0$ is a constant that depends only on $\omega_1$ and $\omega_2$.
\end{proposition}

To prove Proposition~\ref{prop:cov-bound}, in addition to the above property of the smoothed max-relative entropy, we establish the following general result on the existence of a covariant channel satisfying a suitable operator inequality.

\begin{lemma}\label{lem:covariant-truncation}
    Let $X$ be a finite-dimensional system with Hamiltonian $H_X$ and Gibbs state
    $\gamma_X$, and let $v$ be the number of distinct eigenvalues of
    $H_X$. For any states $\omega,\tau\in\mathcal{D}(\mathcal{H}_X)$
    satisfying $\tau\le c\gamma_X$ for some $c\geq1$, and for every $L\geq1$, there exists a time-translation covariant channel $\mathcal{C}:\mathcal{B}(\mathcal{H}_X)\to\mathcal{B}(\mathcal{H}_X)$
    such that
    \begin{align}
        \mathcal{C}(\omega)
        \leq
        (Lcv+1)\gamma_X,\qquad
        \dtr\left(
            \mathcal{C}(\tau),\tau
        \right)
        \le
        \frac{1}{\sqrt{L}}+\frac{1}{2L}.
        \label{eq:covariant-truncation}
    \end{align}
\end{lemma}

\begin{proof}
    Let $H_X=\sum_E E\, P_E$ be the spectral decomposition of $H_X$, and define the pinched state of $\omega$ by
    \begin{equation}
        \overline{\omega}
        :=
        \sum_E P_E\omega P_E.
    \end{equation}
    Using the projections
    \begin{equation}
        \Pi
        :=
        \left\{
        Lc\gamma_X - \overline{\omega}\ge 0
        \right\},
        \qquad
        Q:=I-\Pi,
    \end{equation}
    we define a CPTP map
    \begin{equation}
        \mathcal{C}(\,\cdot\,)
        :=
        \Pi (\,\cdot\,)\Pi
        +
        \operatorname{Tr}[Q(\,\cdot\,)]\gamma_X.
        \label{eq:covariant-truncation-channel}
    \end{equation}
    Since $\overline{\omega}$ and $\gamma_X$ are energy-diagonal, $\Pi$ and $Q$ commute with $H_X$, and hence
    $\mathcal{C}$ is a time-translation covariant channel. By the definition of $\Pi$ and $Q$, we have
    \begin{equation}
        \Pi\overline{\omega}\Pi
        \le
        Lc\,\Pi\gamma_X\Pi,
        \qquad
        Q\overline{\omega}Q
        \ge
        Lc\,Q\gamma_XQ.
        \label{eq:truncation-projector-bounds}
    \end{equation}
    Moreover, the pinching inequality gives $\omega\leq v\overline{\omega}$. Therefore, we obtain
    \begin{align}
        \mathcal{C}(\omega)
        &=
        \Pi\omega\Pi
        +
        \Tr[Q\omega]\gamma_X
        \nonumber\\
        &\le
        v\Pi\overline{\omega}\Pi+\gamma_X
        \nonumber\\
        &\le
        (Lcv+1)\gamma_X,
    \end{align}
    which proves the first operator bound in Eq.~\eqref{eq:covariant-truncation}.

    It remains to estimate the trace distance between $\mathcal{C}(\tau)$ and $\tau$. Since $\tau\leq c\gamma_X$, it follows from Eq.~\eqref{eq:truncation-projector-bounds} that
    \begin{align}
        \Tr[Q\tau]
        \le
        c\Tr[Q\gamma_X]
        \le
        \frac{1}{L}\Tr[Q\overline{\omega}]
        =
        \frac{1}{L}\Tr[Q\omega]
        \le
        \frac{1}{L}.
        \label{eq:truncation-q-bound}
    \end{align}
    Here, the equality follows because $Q$ commutes with the spectral projections of $H_X$. By the triangle inequality, we have
    \begin{align}
        \dtr\left(
        \mathcal{C}(\tau), \tau
        \right)
        &\le
        \frac{1}{2}\|\Pi \tau \Pi - \tau\|_1 + \frac{1}{2}\Tr[Q\tau]\|\gamma_X\|_1\nonumber\\
        &\le
        \frac{1}{2}\|\Pi \tau \Pi - \tau\|_1 + \frac{1}{2}\Tr[Q\tau].
    \end{align}
    By the gentle measurement lemma and Eq.~\eqref{eq:truncation-q-bound}, we obtain
    \begin{align}
        \dtr\left(
        \mathcal{C}(\tau), \tau
        \right)
        &\le
        \sqrt{\Tr[Q\tau]} +\frac{1}{2}\Tr[Q\tau]\nonumber\\
        &\le
        \frac{1}{\sqrt{L}} + \frac{1}{2L},
    \end{align}
    which proves the second bound in Eq.~\eqref{eq:covariant-truncation}.
\end{proof}

We now combine Proposition~\ref{prop:Dmax-asymptotic} and Lemma~\ref{lem:covariant-truncation} to prove Proposition~\ref{prop:cov-bound}.

\begin{proof}[Proof of Proposition~\ref{prop:cov-bound}]
Since $R<R_{\mathrm{CO}}(\rho\to\sigma)$, there exists a sequence of time-translation covariant channels $\Phi_n:\mathcal{B}(\mathcal{H}_S^{\otimes n})\to\mathcal{B}(\mathcal{H}_S^{\otimes m_n})$ such that
\begin{equation}\label{eq:covariant-Phi-bound}
    \lim_{n\to\infty}\dtr\left(
    \Phi_n(\rho^{\otimes n}), \sigma^{\otimes m_n}
    \right)
    =0.
\end{equation}

We first apply Proposition~\ref{prop:Dmax-asymptotic} to the pair $(\sigma,\gamma_S)$ with $\varepsilon=1/m_n$. Since $\gamma_S$ has full support, we have, for sufficiently large $n$,
\begin{align}
    D_{\max}^{1/m_n}
    \left(
        \sigma^{\otimes m_n}
        \|
        \gamma_S^{\otimes m_n}
    \right)
    \le
    m_nD(\sigma\|\gamma_S)
    +
    O(\sqrt{m_n}\log m_n).
\end{align}
Consequently, there exist a state $\tau_n\in\mathcal{B}_{1/m_n}(\sigma^{\otimes m_n})$ and a nonnegative sequence $\{s_n\}$ satisfying $s_n=o(n)$ such that, for all sufficiently large $n$,
\begin{align}
    \dtr\left(
    \tau_n, \sigma^{\otimes m_n}
    \right)
    \le
    \frac{1}{m_n},\qquad
    \tau_n
    \le
    \exp \left(m_nD(\sigma\Vert\gamma_S)
    +s_n\right)\gamma_S^{\otimes m_n},
    \label{eq:taun-bound}
\end{align}
where we used the Fuchs--van de Graaf inequality to obtain the first inequality.

We now apply Lemma~\ref{lem:covariant-truncation} with
\begin{equation}
    X = S^{\otimes m_n},
    \qquad
    \omega=\Phi_n(\rho^{\otimes n}),
    \qquad
    \tau=\tau_n,
    \qquad
    c = \exp \left(m_nD(\sigma\|\gamma_S)
    +s_n\right),
    \qquad
    L=m_n^2.
\end{equation}
Let $v_n$ denote the number of distinct eigenvalues of the $m_n$-copy Hamiltonian $H_S^{(m_n)}$. By definition, we have $v_n\le\binom{m_n+d-1}{d-1}$, and hence $\log v_n = O(\log n)$. The lemma yields a time-translation covariant channel $\mathcal{C}_n$ satisfying
\begin{align}
    \mathcal{C}_n(\Phi_n(\rho^{\otimes n}))
    &\le
    \left[
    m_n^2 v_n \exp \left(m_nD(\sigma\Vert\gamma_S)
    +s_n\right)
    +1
    \right]
    \gamma_S^{\otimes m_n}\nonumber\\
    &=
        \exp \left(m_nD(\sigma\Vert\gamma_S)
    +o(n)\right)
    \gamma_S^{\otimes m_n},\label{eq:C_n-operator-bound}\\
    \dtr\left(
        \mathcal{C}_n(\tau_n),\tau_n
    \right)
    &\le
    \frac{1}{m_n}
    +
    \frac{1}{2m_n^2}.
    \label{eq:C_n-error-bound}
\end{align}
We define a time-translation covariant channel $\Lambda_n$ by
\begin{equation}
    \Lambda_n
    :=
    \mathcal{C}_n\circ\Phi_n.
\end{equation}
Using the triangle inequality and Eqs.~\eqref{eq:taun-bound} and~\eqref{eq:C_n-error-bound}, we obtain
\begin{align}
    \dtr\left(
        \Lambda_n(\rho^{\otimes n}),
        \sigma^{\otimes m_n}
    \right)
    &\leq
    \dtr\left(
        \mathcal{C}_n(\Phi_n(\rho^{\otimes n})),
        \mathcal{C}_n(\tau_n)
    \right)
    +
    \dtr\left(
        \mathcal{C}_n(\tau_n),\tau_n
    \right)
    +
    \dtr\left(
        \tau_n,\sigma^{\otimes m_n}
    \right)
    \nonumber\\
    &\le
    \dtr\left(
        \Phi_n(\rho^{\otimes n}),\sigma^{\otimes m_n}
    \right)
    +
    \dtr\left(
        \mathcal{C}_n(\tau_n),\tau_n
    \right)
    +
    2\dtr\left(
        \tau_n,\sigma^{\otimes m_n}
    \right)
    \nonumber\\
    &\le
    \dtr\left(
        \Phi_n(\rho^{\otimes n}),\sigma^{\otimes m_n}
    \right)
    +
    \frac{3}{m_n}
    +
    \frac{1}{2m_n^2}.
\end{align}
By Eq.~\eqref{eq:covariant-Phi-bound} and $m_n\to\infty$, we obtain Eq.~\eqref{eq:Lambda-convergence}. Moreover, Eq.~\eqref{eq:C_n-operator-bound} gives the required operator bound in Eq.~\eqref{eq:operator-bound}, which completes the proof of Proposition~\ref{prop:cov-bound}.

\end{proof}

\subsubsection{Proof of Lemma~\ref{lem:conditional-erasure-test}}\label{sec:test-proof}

Here we prove Lemma~\ref{lem:conditional-erasure-test}. In the proof, we use quantum Stein's lemma under time-translation symmetry constraints established in Theorems~4.4 and~5.1 of Ref.~\cite{SM:Hiai-2009} applied to the compact group~$\mathbb T$.

\begin{proposition}[Hiai, Mosonyi, and Hayashi~\cite{SM:Hiai-2009}]\label{prop:time-translation-Stein}
Let $\rho\in\mathcal{D}(\mathcal{H}_S)$ be an arbitrary state. For every $\delta>0$, there exists a sequence of operators $\{T_n\}$ on $\mathcal{H}_S^{\otimes n}$ satisfying
\begin{align}
    0\le T_n\le I,
    \qquad
    [T_n,H_S^{(n)}]=0,
\end{align}
such that
\begin{align}\label{eq:T-type-I}
    \lim_{n\to\infty}
    \Tr[T_n\rho^{\otimes n}]
    =
    1
\end{align}
and, for all sufficiently large $n$,
\begin{align}\label{eq:T-type-II}
    \Tr[T_n\gamma_S^{\otimes n}]
    \le
    \exp\left[
    -n\left(D(\rho\Vert\gamma_S)-\delta\right)
    \right].
\end{align}
\end{proposition}

We now use Proposition~\ref{prop:time-translation-Stein} to prove Lemma~\ref{lem:conditional-erasure-test}.

\begin{proof}[Proof of Lemma~\ref{lem:conditional-erasure-test}]
For a fixed $\delta>0$, let $\{T_n\}$  be a sequence of tests on $\mathcal{H}_S^{\otimes n}$ guaranteed by Proposition~\ref{prop:time-translation-Stein}. We transform this test through the energy-conserving  unitary obtained from the Stinespring dilation of the covariant channel $\Lambda_n$ in Eq.~\eqref{eq:dilation} as
\begin{align}\label{eq:def-Pk}
    P_n
    :=
    U_n
    \left(
        T_n\otimes\ketbra{0}{0}_{E_n}
    \right)
    U_n^\dagger.
\end{align}
We now verify that $P_n$ satisfies the required properties in Eqs.~\eqref{eq:test-condition},~\eqref{eq:test-type-I-bound}, and~\eqref{eq:test-type-II-bound}. Since $T_n$ satisfies $0\le T_n\le I$, we have $0\le P_n\le I$. Moreover, since $T_n$ commutes with the Hamiltonian and $\ket{0}_{E_n}$ is an energy eigenstate, we have $[T_n\otimes\ketbra{0}{0}_{E_n}, H_{S}^{(n)}+H_{E_n}]=0$. Together with $[U_n,H_{S}^{(n)}+H_{E_n}]=0$ and $H_S^{(n)} + H_{E_n}=H_S^{(m_n)}+H_{E_n'}$, this implies
\begin{align}
    [P_n,H_{S}^{(m_n)}+H_{E_n'}]=0.
\end{align}
Hence, $P_n$ satisfies Eq.~\eqref{eq:test-condition}. We next estimate $\Tr[P_n \Omega_n]$. Using the definitions of $\Omega_n$ and $P_n$, we find
\begin{align}
    \Tr[P_n\Omega_n]
    &=
    \Tr\!\left[
        U_n
        \left(
            T_n\otimes\ketbra{0}{0}_{E_n}
        \right)
        U_n^\dagger
        U_n
        \left(
            \rho^{\otimes n}\otimes\ketbra{0}{0}_{E_n}
        \right)
        U_n^\dagger
    \right]
    \nonumber\\
    &=
    \Tr[T_n\rho^{\otimes n}].
\end{align}
It therefore follows from Eq.~\eqref{eq:T-type-I} that $\lim_{n\to\infty}\Tr[P_n\Omega_n]=1$, which is Eq.~\eqref{eq:test-type-I-bound}. 

It remains to show Eq.~\eqref{eq:test-type-II-bound}. By Proposition~\ref{prop:cov-bound}, there exists a sequence $r_n=o(n)$ such that
\begin{align}\label{eq:omega-gibbs-bound}
    \omega_n
    =
    \Lambda_n(\rho^{\otimes n})
    \le
    \exp\!\left[
        m_nD(\sigma\|\gamma_S)+r_n
    \right]\gamma_S^{\otimes m_n}.
\end{align}
Consequently, we have
\begin{align}
    \Tr\!\left[
        P_n(\omega_n\otimes\gamma_{E_n'})
    \right]
    &\le
    \exp\!\left[
        m_nD(\sigma\|\gamma_S)+r_n
    \right]
    \Tr\!\left[
        P_n(\gamma_S^{\otimes m_n}\otimes\gamma_{E_n'})
    \right]\nonumber\\
    &=
    \exp\!\left[
        m_nD(\sigma\|\gamma_S)+r_n
    \right]
    \Tr\!\left[
        (T_n\otimes \ketbra{0}{0}_{E_n})(\gamma_S^{\otimes n}\otimes\gamma_{E_n})
    \right],
    \label{eq:reference-bound-first}
\end{align}
where we used the fact that $U_n$ conserves the total energy and therefore leaves the Gibbs state $\gamma_S^{\otimes n}\otimes\gamma_{E_n}=\gamma_S^{\otimes m_n}\otimes\gamma_{E_n'}$ invariant. Since $\ket{0}_{E_n}$ has energy zero, we obtain
\begin{align}
    \Tr\!\left[
        (T_n\otimes \ketbra{0}{0}_{E_n})(\gamma_S^{\otimes n}\otimes\gamma_{E_n})
    \right]
    &=
    \Tr[T_n\gamma_S^{\otimes n}]\,
    \mel{0}{\gamma_{E_n}}{0}
    \nonumber\\
    &=
    \frac{1}{Z_{E_n}}\Tr[T_n\gamma_S^{\otimes n}]
    \nonumber\\
    &\le
    \frac{1}{Z_{E_n}}
    \exp\left(-n(D(\rho\|\gamma_S)-\delta)\right),
\end{align}
where the last inequality follows from Eq.~\eqref{eq:T-type-II}. Substituting this into Eq.~\eqref{eq:reference-bound-first} gives
\begin{align}
    \Tr\!\left[
        P_n(\omega_n\otimes\gamma_{E_n'})
    \right]
    \le
    \frac{1}{Z_{E_n}}
    \exp\!\left[
        -n\left(D(\rho\|\gamma_S)-\delta\right)
        +m_nD(\sigma\|\gamma_S)
        +r_n
    \right],
\end{align}
which proves Eq.~\eqref{eq:test-type-II-bound}. This completes the proof of Lemma~\ref{lem:conditional-erasure-test}.
\end{proof}

\end{document}